\documentclass[11pt]{amsart}
\usepackage{mathtools,amssymb}
\usepackage{physics}
\usepackage{xcolor}
\usepackage{microtype}
\usepackage{fullpage}
\AddToHook{env/thebibliography/begin}{\raggedright}
\usepackage[hidelinks]{hyperref}
\usepackage{cleveref}

\newtheorem{theorem}{Theorem}
\newtheorem{lemma}[theorem]{Lemma}  %

\newtheorem{conjecture}[theorem]{Conjecture}

\newcommand{\Exp}{\mathbb{E}}

\theoremstyle{definition}

\theoremstyle{remark}

\newcommand{\poly}{\textrm{poly}}
\newcommand{\eps}{\varepsilon}
\newcommand{\F}{\mathbb{F}}
\DeclareMathOperator*{\E}{\mathbb{E}}
\newcommand{\Z}{\mathbb{Z}}
\newcommand{\N}{\mathbb{N}}
\newcommand{\C}{\mathbb{C}}

\newcommand{\calC}{\mathcal{C}}
\newcommand{\calF}{\mathcal{F}}
\newcommand{\calS}{\mathcal{S}}
\newcommand{\one}{\mathbf{1}}

\newcommand{\FF}{\mathbb{F}}
\newcommand{\stab}{\textsf{stab}}

\newcommand{\la}{\langle}
\newcommand{\ra}{\rangle}

\newcommand{\Id}{\mathrm{I}}

\newcommand{\Diag}{\mathrm{Diag}}

\newcommand{\Lcal}{\mathcal{L}}
\newcommand{\Vcal}{\mathcal{V}}
\newcommand{\Cliff}{\mathrm{Cliff}}

\newcommand{\Stab}{\mathrm{Stab}}

\DeclareMathOperator{\codim}{codim}

\title[Additive combinatorics and quantum information]{Additive Combinatorics and Quantum Information Theory}
\author[J. Bri\"et]{Jop Bri\"et}
\address{Jop Bri\"et, CWI and Leiden University}
\author[D. Castro-Silva]{Davi Castro-Silva}
\address{Davi Castro-Silva, University of Warwick}
\author[A. Dutt]{Arkopal Dutt}
\address{Arkopal Dutt, IBM Research}
\author[T. Gur]{Tom Gur}
\address{Tom Gur, University of Cambridge}
\thanks{This survey will appear in the Complexity Theory Column of \emph{ACM SIGACT News}.}
\thanks{TG is supported by ERC Starting Grant 101163189 and UKRI Future Leaders Fellowship MR/X023583/1.}

\begin{document}

\begin{abstract}
    In recent years, deep connections have emerged between quantum information theory and additive combinatorics, yielding new algorithms and mathematical insights in both fields. We survey these bidirectional connections, highlighting the interplay of structural theorems and higher-order Fourier analysis with quantum testing and learning, average-case complexity, de-quantization, and structure-versus-randomness decompositions.
    
\end{abstract}

\maketitle

\section{Introduction}
At its core, additive combinatorics is a field of mathematics that investigates relationships between combinatorial, analytic, and algebraic notions of structure in sets, groups, and functions. The various tools for studying these structures have led to applications in different fields of theoretical computer science including pseudorandomness, communication complexity, property testing, coding theory, and beyond~\cite{lovett2017additive}. In recent years, we have seen the emergence of deep connections between additive combinatorics and quantum information theory, leading to new algorithms and mathematical insights in both fields. In this survey, we highlight a few of these connections and their applications.

A common theme in additive combinatorics involves extracting algebraic structure
from approximate combinatorial or analytic structure. For example, consider a set $A\subseteq \F_2^n$ whose \emph{sumset} $A+A = \{a+a'\mid a,a'\in A\}$ is not much larger than $A$ itself. Since any subspace $V$ satisfies $V+V=V$, small sumset growth can be viewed as a combinatorial measure of approximate group structure. The \emph{Polynomial Freiman--Ruzsa Theorem} (PFR) \cite{GowersGreenMannersTao25} tells us that if $|A+A|\leq K|A|$, then $A$ can be covered by $\poly(K)$ translates of a subspace of size at most $|A|$. This provides a means to transition from combinatorial to algebraic notions of structure.

Another example, which provides an analytic perspective on structure via higher-order Fourier analysis, is the Gowers $U^k$ norm of a function $f:\F_2^n\to \C$, given by
\begin{equation}\label{eq:def_U3}
    \|f\|_{U^k}^{2^k} = \mathbb{E}_{x,h_1,\dots,h_k\in\mathbb{F}_2^n} \Delta_{h_1}\cdots\Delta_{h_k}f(x)  
\end{equation}
where $\Delta_hf(x) = f(x+h)\overline{f(x)}$ is the multiplicative derivative of~$f$.
The case where $k=3$ will be particularly relevant for us, and is tightly connected to ``quadratic structure'' in functions.
Since the third discrete derivative of a quadratic polynomial $q:\F_2^n\to\F_2$ vanishes, one easily sees that quadratic phase functions $(-1)^{q(x)}$ have $U^3$ norm equal to~$1$, the maximal possible value for 1-bounded functions (i.e., $\|f\|_{\infty} \leq 1$).
The \emph{Polynomial Gowers Inverse theorem} (PGI) \cite{Samorodnitsky07,GowersGreenMannersTao25}, a centerpiece result in quadratic Fourier analysis, shows this is a robust property: 1-bounded functions with $\|f\|_{U^3} \geq \tau$ must have $\poly(\tau)$-correlation with a quadratic phase function (i.e., $|\E_x f(x)(-1)^{q(x)}|\geq \poly(\tau)$).
Hence, we can study global quadratic structure via a locally estimable statistic, an important insight for algorithmic applications.
Remarkably, it turns out that PFR and PGI are mathematically equivalent \cite{Lovett12,GreenTao10}.

The machinery provided by additive combinatorics allows us to argue about structure that is prevalent throughout quantum information theory. For example, the quadratic structure encoded by the $U^3$ norm turns out to be closely related to \emph{stabilizer states}, which are a central family of quantum states. We can characterize stabilizer states as the extremizers of the $U^3$ norm amongst $L^2$-normalized complex-valued functions (i.e., quantum states) \cite{eisner2012large,ad2025testing}. A quantum analogue of PGI makes this characterization robust, showing that states with large $U^3$ norm have polynomially large correlation with a stabilizer state~\cite{ad2025testing}. This connection provides new approaches for designing algorithms for testing stabilizer states~\cite{ad2025testing,bvdh2025testing,mt2025testing}, learning stabilizer states~\cite{ad2026structure,adgg2026marton}, and ultimately leads to algorithmic structure-versus-randomness decompositions of quantum states~\cite{ad2026tomoextent}.

Perhaps more surprisingly, quantum information theory can also lead to insights in additive combinatorics and combinatorial algorithms.
The connection between quadratic Fourier analysis and the stabilizer formalism exposes the role of symplectic geometry in the former area.
Techniques developed in the context of quantum stabilizer learning were recently used to provide a lossless version of the Quadratic Goldreich-Levin theorem, which gives a classical algorithm to obtain near-maximal quadratic correlators of a given function~$f$ \cite{BrietCastroSilva2025QuadraticGoldreichLevin}.  
Combining these ideas with an algorithmic form of the PGI–PFR equivalence gives rise to both a classical and a quantum algorithmic Polynomial Freiman–Ruzsa theorem, which provide efficient ways to learn an explicit description of a Freiman--Ruzsa covering subspace \cite{ArunachalamCastroSilvaDuttGur2025AlgPFR,CBADG26}.

The correspondence between uniformity norms and quantum structure also extends beyond stabilizer states to quantum operations.
Non-commutative extensions of the Gowers $U^k$ norms capture low-degree structure encoded by the \emph{Clifford hierarchy}~\cite{buQuantumHighOrderAnalysis2025} and approximate polynomial mappings between groups (such as group representations)~\cite{GowersHatami:2017, ChiffreOzawaThom:2019, JamneshanThom:2026}.
The developing theory of non-commutative higher-order Fourier analysis has given rise to new property-testing algorithms for the Clifford hierarchy~\cite{hinsche2025cliffordtestingalgorithmslower, Bao:near-extremizers} and robust self-testing and rigidity in non-local games~\cite{vidick:braiding}.

Beyond the Clifford hierarchy and the Polynomial Freiman--Ruzsa theorem, new connections have been recently discovered between quantum average-case complexity and Bogolyubov-type theorems. In their basic form, such theorems complement PFR by showing that for an \emph{arbitrary} dense set $A\subseteq\F_2^n$, its four-fold sumset $4A$ contains a large subspace. Combined with efficient quantum verification, this additive structure admits reductions that transform weak average-case algorithms into algorithms that succeed with high probability on every inputs~\cite{asadi2022worst,AsadiGolovnevGurShinkarSubramanian2024QuantumWCAverageLinear}. Moreover, a quadratic extension of Bogolyubov's lemma produces quadratic varieties supporting local correction beyond linear problems, enabling quantum worst-case-to-average-case reductions for quadratic problems~\cite{CGGW26}.

\paragraph{Organization.} This survey will cover all the topics above, focusing on a conceptual perspective.
For simplicity, we will restrict our attention to the group $\F_2^n$ (corresponding to $n$-qubit quantum states), even when the stated results hold more generaly. In \Cref{sec:stab}, we discuss connections between Gowers norms and stabilizer states, as well as their applications to quantum property testing and structure-versus-randomness decompositions of quantum states. In \Cref{sec:apfr}, we present the connections between stabilizer learning, the Quadratic Goldreich-Levin theorem, and the proof of the algorithmic Polynomial Freiman--Ruzsa theorem via de-quantization of a quantum tomography protocol.
In \Cref{sec:non-comm}, we discuss the connections between higher-order Gowers uniformity norms and the Clifford hierarchy via non-commutative higher-order Fourier analysis.
Finally, in \Cref{sec:bogo}, we show the connection between Bogolyubov-type theorems and quantum average-case complexity, including a quadratic extension to Bogolyubov's theorem.

\section{Quantum stabilizer Fourier analysis}
\label{sec:stab}
In this section, we showcase how tools and ideas from additive combinatorics can be used to test and learn \emph{structure} in quantum states. We first introduce quantum computing specific notation along with a definition of the Gowers $U^3$ norm for quantum states in Section~\ref{subsec:qnot}. In Section~\ref{subsec:testing_stabilizers}, we give an inverse theorem for this norm, which will allow us to solve a related quantum property testing task. Finally, in Section~\ref{subsec:stab_decompositions}, we describe how this leads to algorithmic decomposition results for quantum states.

\subsection{Gowers norms and stabilizer states}\label{subsec:qnot}
We first introduce some concepts and notation that will be used throughout this section. For $x,y \in \F_2^{2n}$, we define their \emph{symplectic inner product} by
$$[x, y] = x_1\cdot y_2 + x_2\cdot y_1, \quad \text{where $x=(x_1,x_2)$, $y=(y_1,y_2) \in \F_2^{2n}$.}$$
A subspace $S \leq \F_2^{2n}$ is \emph{isotropic} if $[x,y]=0$ for all $x,y \in S$, and it is a \emph{Lagrangian subspace} if it is isotropic and has maximal size (i.e., $|S| = 2^n$).

\paragraph{Weyl operators.}
We will work with the $n$-qubit Pauli group $\mathcal{P}_n := \{\pm i, \pm 1\} \times \{I,X,Y,Z\}^{\otimes n}$, where $I$, $X$, $Y$ and $Z$ denote the standard single-qubit Pauli matrices given by
$$
I=\begin{pmatrix}
1 & 0\\
0 & 1
\end{pmatrix},\quad X=\begin{pmatrix}
0 & 1\\
1 & 0
\end{pmatrix},\quad Y=\begin{pmatrix}
0 & -i\\
i & 0
\end{pmatrix},\quad Z=\begin{pmatrix}
1 & 0\\
0 & -1
\end{pmatrix}.
$$
We will also define the \emph{Weyl operators}, which are elements of $\mathcal{P}_n / \la iI \ra$. For $x=(a,b)\in \mathbb{F}_2^{2n}$, we denote
\begin{equation}\label{eq:def_weyl_ops}
W_x=i^{a\cdot b} (X^{a_1}Z^{b_1}\otimes X^{a_2}Z^{b_2} \otimes \cdots \otimes X^{a_n}Z^{b_n}),
\end{equation}
where $a\cdot b$ in the exponent of~$i$ is computed over~$\Z$ rather than~$\F_2$. The Weyl operators $\{W_x\}_{x \in \FF_2^{2n}}$ are Hermitian and form an orthonormal basis of $\mathbb{C}^{2^n\times 2^n}$ under the normalized trace inner product, i.e.,
$$\langle W_x, W_y\rangle := 2^{-n} \mathrm{tr}(W_x^* W_y) = \one[x=y].$$
One can then express every $n$-qubit state $\ket{\psi}$ in terms of its Pauli decomposition:
\begin{equation}\label{eq:pauli_decomposition_states}
\begin{gathered}
  \ketbra{\psi}{\psi} = 2^{-n} \sum \nolimits_{x\in \mathbb{F}_2^{2n}} \alpha_x W_x, \\ 
  \text{where } \alpha_x = \tr(W_x \ketbra{\psi}{\psi}), \qquad 2^{-n} \sum \nolimits_{x\in \F_2^{2n}} \alpha_x^2=1.
\end{gathered}
\end{equation}
The $\alpha_x$ are called the \emph{Pauli coefficients} of~$\ket{\psi}$, analogously to a function's Fourier coefficients, and they are always real (since Weyl operators are Hermitian). Finally, whether two Weyl operators commute or not is determined by the symplectic inner product of their corresponding strings:
$$W_xW_y = (-1)^{[x,y]}W_yW_x.$$

\paragraph{Characteristic distribution.}
We define the \emph{characteristic distribution} of $\ket{\psi}$ as $p_\Psi(x) = 2^{-n} \alpha_x^2$, which satisfies $\sum_{x \in \FF_2^{2n}} p_\Psi(x)=1$ (by Eq.~\eqref{eq:pauli_decomposition_states}). It is possible to sample from the characteristic distribution by carrying out a routine called Bell sampling on $\ket{\psi} \otimes \ket{\psi^\star}$, where $\ket{\psi^\star}$ is the state's conjugate~\cite{montanaro2017learning}. However, when one does not have access to copies of the state's conjugate, it is convenient to work with the \emph{Weyl distribution}~\cite{gross2021schur}, denoted by $q_\Psi$ and defined as the convolution of $p_\Psi$:
\begin{equation}    \label{eq:weyl_distribution}
q_\Psi(x) = \sum\nolimits_{y \in \mathbb{F}_2^{2n}} p_\Psi(y) p_\Psi(x+y).
\end{equation}
We can sample from the Weyl distribution by simply carrying out Bell difference sampling on $4$ copies of $\ket{\psi}$, as was shown in~\cite{gross2021schur}, without requiring access to the state's conjugate $\ket{\psi^\star}$.

\subsubsection{Stabilizer states}
Our primary set of \emph{structured} quantum states will be $n$-qubit stabilizer states $\Stab(n)$,
which can be defined in many different ways. They can be expressed as
\begin{equation}\label{eq:stab_state_quadratic}
\ket{\psi} = |A|^{-1/2} \sum \nolimits_{x \in A} i^{\ell(x)} (-1)^{q(x)} \ket{x},
\end{equation}
where $A$ is an affine subspace, $\ell : \FF_2^n \rightarrow \FF_2$ is a linear function and $q : \FF_2^n \rightarrow \FF_2$ is a quadratic function. These states encode \emph{non-classical quadratic polynomials} from additive combinatorics restricted to affine subspaces. Equivalently, the set of stabilizer states is obtained by applying \emph{Clifford unitaries} to $\ket{0}^{\otimes n}$; these unitaries normalize the Pauli group and are generated by Hadamard, phase $S$, and two-qubit \textsf{CNOT} gates.

A stabilizer state is also the unique $+1$ eigenstate of a fully commuting set of $2^n$ Paulis. Let $\mathcal{S}$ be the corresponding set of $2n$-bit strings corresponding to these Weyl operators (after ignoring phase). For $\ket{\psi} \in \Stab(n)$, we then have that $\la \psi | W_x | \psi \ra \in \{\pm 1\}$ if $x \in \mathcal{S}$ and $\la \psi | W_x | \psi \ra = 0$ otherwise. Thus, the characteristic distribution of a stabilizer state $\ket{\psi}$ is simply the uniform distribution over $\mathcal{S}$,
$$
p_\Psi(x) = 2^{-n} \mathbf{1}[x \in \mathcal{S}], \text{ and } q_\Psi(x) = p_\Psi(x).
$$
We also note that $\mathcal{S} \leq \FF_2^{2n}$ is a Lagrangian subspace, since it corresponds to a set of $2^n$ pairwise commuting Weyl operators.

\subsubsection{Gowers $U^3$ norm of quantum states}
To define the Gowers norm of a quantum state $\ket{\psi}$, we will follow the convention in~\cite{mehraban2024quadratic,ad2025testing}. Let $\ket{\psi} = \sum_{x \in \F_2^n} f(x)\ket{x}$, where $f:\F_2^n\to \C$ is its amplitude function and $\|f\|_{\ell^2} = 1$. We then define
\begin{equation}\label{eq:def_U3_states}
\|\ket{\psi}\|_{U^3} := 2^{n/2} \|f\|_{U^3},
\end{equation}
where the pre-factor of $2^{n/2}$ is to account for the normalization for $f$ ($\ell^2$ vs $L^2$). It follows from H\"older's inequality that $\|f\|_{U^3}\leq \|f\|_{L^2}$; in particular, the~$U^3$ norm of a quantum state always lies in~$[0,1]$.
It turns out that the extremizer states -- those with unit $U^3$ norm -- coincide precisely with the set of stabilizer states.
This was implicitly shown in~\cite{eisner2012large} and later rediscovered in~\cite{ad2025testing}.

To build some intuition for what the Gowers $U^3$ norm measures in the context of quantum states, let us first describe some of its properties. Recall that the classical $U^3$ norm measures the expectation over uniformly random threefold multiplicative derivatives~(Eq.~\eqref{eq:def_U3}). Using the definition of Weyl operators (Eq.~\eqref{eq:def_weyl_ops}), it can be shown that $|\la \psi | W_{(v,w)} | \psi \ra| = 2^n |\widehat{\Delta_vf} (w)|$, where~$f$ corresponds to the amplitudes of~$\ket{\psi}$. Combining this with the well-known identity
$\norm{f}_{U^3}^8 = \Exp_v [ \sum_{w} |\widehat{\Delta_v f}(w)|^4 ]$, Eq.~\eqref{eq:def_U3_states} gives us
\begin{align*}
  \|\ket{\psi}\|_{U^3}^8 &= 2^{4n} \Exp_{v\in \F_2^n} \left[ \sum \nolimits_{w\in \F_2^n} |\widehat{\Delta_vf}(w)|^4 \right] \\
    &= 2^{-n} \sum \nolimits_{x\in \F_2^{2n}} |\la \psi | W_x | \psi \ra|^4 \\
    &= \Exp_{x \sim p_\Psi}\left[|\la \psi | W_x | \psi \ra|^2 \right].
\end{align*}
This shows that the Gowers $U^3$ norm of a quantum state measures the average squared-Weyl expectation $|\la \psi | W_x | \psi \ra|^2$ when $x$ is drawn from the characteristic distribution.
Using this characterization of the $U^3$ norm and the fact that $q_\Psi$ is the convolution of $p_\Psi$ with itself, it follows that~\cite{ad2025testing}
\begin{equation} \label{eq:U3bounds}
    \|\ket{\psi}\|_{U^3}^8 \geq \Exp_{x \sim q_\Psi}\left[|\la \psi | W_x | \psi \ra|^2 \right] \geq \|\ket{\psi}\|_{U^3}^{16}.
\end{equation}
As a consequence, the $q_\Psi$-average of the squared-Weyl expectations gives a good approximation of the $U^3$ norm. This comes in handy, as this quantity can be measured using only access to copies of the state $\ket{\psi}$, in contrast with a $p_\Psi$-average which would require additional access to the state's conjugate.

\subsection{Tolerant testing stabilizer states}\label{subsec:testing_stabilizers}
To motivate the utility of an inverse theorem for the Gowers norm of quantum states, we introduce a quantum property testing problem that is relevant in this context.
This is inspired by how the inverse theorem for the $U^3$ norm of Boolean functions was originally phrased in the context of testing degree-$2$ phase polynomials~\cite{Samorodnitsky07}.

\paragraph{Problem.} The problem we consider is that of \emph{tolerant testing stabilizer states}, and is stated as follows. Let $\calF_{\stab}(\ket{\psi}) := \max_{\ket{\phi} \in \Stab(n)} |\la \phi | \psi \ra|^2$ denote the maximal fidelity of $\ket{\psi}$ with any stabilizer state, which we will call the \emph{stabilizer fidelity}. Given copies of an unknown pure state $\ket{\psi}$ and parameters $1 \geq \varepsilon_1 > \varepsilon_2 > 0$, the goal is to decide if
$$
\calF_{\stab}(\ket{\psi}) \geq \varepsilon_1 \text{ or } \calF_{\stab}(\ket{\psi}) \leq \varepsilon_2,
$$
promised that one of these cases holds. In terms of the infidelity distance, the two cases are then $1 - \calF_{\stab}(\ket{\psi}) \leq 1 - \varepsilon_1$ and $1 - \calF_{\stab}(\ket{\psi}) \geq 1 - \varepsilon_2$.

\subsubsection{An intolerant tester and a 99\% inverse theorem}
Gross, Nezami and Walter~\cite{gross2021schur} previously gave an \emph{intolerant} stabilizer tester, i.e., considered parameters $\varepsilon_1 = 1$ and $\varepsilon_2 \leq 1 - \varepsilon$ for some constant $\varepsilon > 0$. This was subsequently improved in \cite{grewalEfficientLearningQuantum2024} to handle $\varepsilon_1$ slightly smaller than $1$. The tester of \cite{gross2021schur} proceeds as follows:
perform Bell difference sampling on four copies of $\ket{\psi}$ to produce $x \sim q_\Psi$, then measure the Pauli operator $W_x$ on two fresh copies of $\ket{\psi}$ and accept iff the two outcomes agree.
If we define 
$$
T_\Psi := \Exp_{x \sim q_\Psi}[|\la \psi | W_x | \psi \ra|^2],
$$
then the acceptance probability can be shown to equal $(1 + T_\Psi)/2$. For a stabilizer state, since $q_\Psi = p_\Psi$ is supported on its stabilizer group, every sampled Pauli has expectation of $\pm 1$, and so the test accepts with certainty. The soundness analysis of~\cite{gross2021schur} which was improved by \cite{grewalEfficientLearningQuantum2024} revealed that this statistic can be related to the stabilizer fidelity as 
\begin{equation}\label{eq:soundness_intolerant_stab_tester}
T_\Psi^{1/6} \geq \calF_\stab(\ket{\psi}) \geq (4 T_\Psi - 1)/3,    
\end{equation}
which through Eq.~\eqref{eq:U3bounds} can be viewed as a ``99\% inverse theorem'' for the $U^3$ norm of quantum states. This yields a constant-copy intolerant tester with perfect completeness. The obstacle to full tolerance is clear from the above: once $T_\Psi \leq 1/4$, the lower bound becomes vacuous. In particular, a moderately large value of $T_\Psi$ does not directly imply positive stabilizer fidelity from their result. One way to achieve a tolerant tester would then be to obtain such an implication, which (by Eq.~\eqref{eq:U3bounds}) is ultimately a $1\%$ inverse theorem for the $U^3$ norm of quantum states.

\subsubsection{1\% inverse theorem}
\label{sec:u3l2inv}
The main result of~\cite{ad2025testing} (see also \cite{abd2024note,bvdh2025testing,mt2025testing}) is a quantum $U^3$ inverse theorem and the resulting tolerant tester. In particular, they show that there is a universal constant $C > 1$ such that
\begin{equation}\label{eq:inverse_thm_states}
\|\ket{\psi}\|_{U^3}^8 \geq \gamma \implies \calF_{\stab}(\ket{\psi}) \geq \Omega(\gamma^C)
\end{equation}
We now give a brief proof sketch of this result.

\paragraph{Obstacles to adapting the inverse theorem for Boolean functions.} 
A conceptual starting point for obtaining a $U^3$ inverse theorem for quantum states is the proof strategy of the inverse theorem for Boolean functions by Samorodnitsky~\cite{Samorodnitsky07}. Together with the PFR theorem, this result shows that for any $f: \FF_2^n \rightarrow \{-1,1\}$, we have
$$
\|f\|_{U^3} \geq \gamma \implies \max_{q \text{ is quadratic}} \left| \Exp_{x}\Big[ f(x) (-1)^{q(x)} \Big] \right| \geq \poly(\gamma).
$$
This converts the easily-estimable local statistic $\|f\|_{U^3}$ into global correlation with a quadratic phase polynomial, and thereby giving a tolerant tester. Directly translating Samorodnitsky's proof to arbitrary quantum states, however, encounters several obstacles. The proof starts by defining a \emph{random choice function} $\phi: \F_2^n \rightarrow \F_2$ by sampling $\phi(x)=\alpha$ with probability $\widehat{\Delta_xf}(\alpha)^2$ and then considers the set $\{(x,\phi(x))\}_{x \in \F_2^n}$. For arbitrary quantum states, these weights may not define a probability distribution for each $x$. Consider the stabilizer state $(\ket{0}^n + \ket{1}^n)/\sqrt{2}$. Here, $\phi(x)=0 , \,\, \forall x \neq \{0^n,1^n\}$ so this choice function is undefined. 

Suppose the above is circumvented. At some point in Samorodnitsky's proof, we encounter a large subgroup $V \leq \F_2^{2n}$. From the analysis of \cite{gross2021schur}, we know that the stabilizer fidelity is lower bounded by the $p_\Psi$-mass over any Lagrangian subspace. However, $V$ itself may not be Lagrangian and can contain many anticommuting Paulis. One might then attempt to cover $V$ by a small number of Lagrangian subspaces. However, a generic covering by Lagrangian subspaces can cost a factor depending on $n$~\cite{king2025triply}, destroying the desired dimension-independent guarantee of the inverse theorem.

\paragraph{Proof sketch.}
We now give a proof sketch of the inverse theorem which circumvents the above obstacles. Suppose the unknown state $\ket{\psi}$ satisfies $\|\ket{\psi}\|_{U^3} \geq \gamma$. The proof strategy is to start with a fairly unstructured but large set $S_1$ of Weyl operators that has non-negligible measure under the characteristic distribution, in particular $p_\Psi(S_1) \geq \poly(\gamma)$.
Next, we use standard tools from additive combinatorics to find  structured sets inside $S_1$, while losing only $\poly(\gamma)$ factors in the $p_\Psi$ measure.
Making crucial use of symplectic geometry over~$\F_2^{2n}$, we end up with stabilizer group, corresponding to a Lagrangian subspace $L\leq \F_2^{2n}$, such that $p_\Psi(L) \geq \poly(\gamma)$.
Finally, using the fact that the stabilizer fidelity of $\ket{\psi}$ is lower bounded by the maximal probability mass over any Lagrangian subspace~\cite{gross2021schur}, we obtain the desired result. 
We now trace these steps in a bit more detail.
\vspace{1mm}

\noindent \emph{1. Approximate subgroup.} Our starting point is the set of Weyl operators with high expectation values, $S_1 = \{x \in \F_2^{2n} : |\la \psi | W_x | \psi \ra|^2 \geq \gamma/4\}$.
By Markov's inequality, $|S_1| \geq (\gamma/2)\cdot 2^n$, and so $S_1$ has characteristic weight~$\poly(\gamma)$. The first step is to show that high $U^3$ norm of $\ket{\psi}$ implies that there exists a set $S \subseteq S_1$ which has size $[\gamma^2,1/\gamma]\cdot 2^n$, contains the origin (corresponding to~$I$), and is an \emph{approximate subgroup} in the sense that it is approximately closed under pairwise addition of its elements:
\begin{equation}\label{eq:approx_subgroup}
\Pr_{x,y \in S}[x + y \in S] \geq \poly(\gamma).    
\end{equation}
To obtain $S$, we sample it randomly by keeping each $x\in S_1$ independently with probability~$2^n p_\Psi(x)$. 
It then follows that with high probability, the restrictions $p_\Psi$ and~$q_\Psi$ to~$S$ have non-negligible correlation, from which the approximate subgroup behavior of $S$ in turn follows by~\eqref{eq:approx_subgroup}.
\vspace{1mm}

\noindent \emph{2. Results from additive combinatorics.} At this point, we can use the Balog--Szemer\'edi--Gowers (BSG) theorem~\cite{TaoVu2006}, which states there exists a set $S' \subseteq S$ of size $|S'| \geq \gamma |S|$ and  doubling $|S' + S'| \leq \poly(1/\gamma)|S'|$. The PFR theorem then implies that there is a subspace~$V$ of size at most~$|S'$ such that at least a $\poly(1/\gamma)$-fraction of~$S'$ is covered by some coset of~$V$.
Using arguments based on the symplectic Fourier transform, it follows that $p_\Psi(V) \geq \poly(\gamma)$.
\vspace{1mm}

\noindent \emph{3. Stabilizer covering.} We have so far identified a subgroup $V \leq \F_2^{2n}$ but this need not be Lagrangian. Putting its symplectic form in canonical coordinates separates $k$ genuinely noncommuting qubit
directions from an isotropic part. By analyzing the $k$-qubit reduced density matrices of $\ket{\psi}$, it follows from an uncertainty principle that $k=O(\log(1/\gamma))$ 
This implies that $V$ can be covered by $2^k=\poly(1/\gamma)$ Lagrangian subspaces, and therefore, there exists a Lagrangian subspace $L$ for which $p_\Psi(L) \geq \poly(\gamma)$.
\vspace{1mm}

Combining this with the previously mentioned analysis of \cite{gross2021schur} then concludes the proof of the~$U^3$ inverse theorem for quantum states~(Eq.~\eqref{eq:inverse_thm_states}). Recall that $\|\ket{\psi}\|_{U^3}$ is polynomially related to the statistic $T_\Psi$, which can be estimated up to $\varepsilon$-accuracy using $O(1/\varepsilon^2)$ copies of $\ket{\psi}$. A $\poly(1/\varepsilon)$-time tolerant tester then follows for parameters $\varepsilon_2 \leq \varepsilon_1^C$ from Eq.~\eqref{eq:inverse_thm_states} and using the first inequality of Eq.~\eqref{eq:soundness_intolerant_stab_tester}.

\paragraph{Potential improvements.} The main limitation of the current tolerant tester is the requirement that $\varepsilon_2 \leq \varepsilon_1^C$ for some constant $C > 1$, which does not cover the general additive-gap of $\varepsilon_2 - \varepsilon_1 \geq 1/\poly(n)$. This leads to the following (equivalent) open questions:
\begin{enumerate}
    \item \emph{Can we tolerantly test stabilizer states in $\poly(n)$-time for parameters satsifying $\varepsilon_2 - \varepsilon_1 = 1/\poly(n)$?}
    \item \emph{Can we estimate the stabilizer fidelity of a quantum state in polynomial time?}
\end{enumerate}

\subsection{Stabilizer decompositions of quantum states}\label{subsec:stab_decompositions}
So far, we have shown that one can efficiently detect if a given quantum state has high stabilizer fidelity via the Gowers $U^3$ norm. One may then ask if such structure can be not only detected, but also \emph{efficiently extracted}. We now formalize this task.

\subsubsection{Self-correction of stabilizer states}
Agnostic tomography of stabilizer states aims to determine a stabilizer state that is closest to an unknown state $\ket{\psi}$, i.e., output $\ket{\phi} \in \Stab(n)$ such that $|\la \phi | \psi \ra|^2 \geq \calF_{\stab}(\ket{\psi}) - \varepsilon$ for a given $\varepsilon > 0$~\cite{grewalImprovedStabilizerEstimation2024}. The best known algorithm for this task runs in $\poly(n,(1/\varepsilon)^{\log(1/\varepsilon)})$ time~\cite{ChenGongYeZhang25}. Hoping for a polynomial-time algorithm in the regime where $\eps = 1/\poly(n)$, the authors of \cite{ad2025testing} instead asked the following weaker question, which they call \emph{self-correction} for stabilizer states: \emph{Given copies of $\ket{\psi}$ with $\calF_{\stab}(\ket{\psi}) \geq \tau$, can we efficiently learn $\ket{\phi} \in \Stab(n)$ such that $|\la \phi | \psi \ra|^2 \geq \tau^C$ for some constant $C \geq 1$?}

The authors of \cite{ad2026structure,adgg2026marton} give a $\poly(n,1/\tau)$-time self-correction algorithm by algorithmizing the proof of the inverse theorem (Eq.~\eqref{eq:inverse_thm_states}). The main challenge is that all the relevant sets from the proof of the inverse theorem in Section~\ref{sec:u3l2inv} were exponentially large. The algorithmic strategy of \cite{ad2026structure} is to maintain only sample or membership query access to these sets: $(i)$ it can be shown that Bell difference sampling gives sample access to $S$ with high probability, $(ii)$ a quantum BSG test is introduced to create membership test for $S'$, $(iii)$ a basis for the subgroup $V$ is then determined with the access of $(i),(ii)$, and $(iv)$ finally learning a high-fidelity stabilizer state from Lagrangian subspaces covering $V$. We refer the reader to \cite{ad2026structure} for more details regarding the protocol.

\subsubsection{Structured stabilizer decompositions}
After having learned some structure, the natural question is if we can \emph{boost} this to learn a more global description of the state. This idea underlies the \emph{structure vs.~randomness} paradigm, where one decomposes functions into a ``structured part'' that is easier to analyze and a ``pseudorandom part'' that behaves like random noise and may be discarded. Moreover, an appropriate norm (such as the Gowers norm) usually plays the role of distinguishing the two: a large norm indicates structure, while a small norm indicates pseudorandomness. This paradigm has been instrumental in obtaining several influential results in mathematics and theoretical computer science~\cite{tao2007dichotomy,tao2007structure,trevisan2009regularity,santhanam2007circuit,oliveira2017pseudodeterministic,alweiss2020improved,alon2003testing,bhattacharyya2010optimal,HatamiHatamiLovett2019HOFA,tulsiani2014quadratic,kim2023cubic,
cohen2021structure,chen2022beyond}. 
We next comment on how a similar structure vs.~randomness paradigm can be developed for \emph{quantum states}.

\paragraph{Classical decomposition results.}
To showcase what we are after, let us consider the \emph{weak regularity lemma} for functions $f : \FF_2^n \rightarrow \mathbb{C}, \norm{f}_\infty \leq 1$ from~\cite{trevisan2009regularity} which states that for any class of functions $\calC = \{h \mid h : \FF_2^n \rightarrow \{-1,1\}\}$, there exists a decomposition
\begin{equation}\label{eq:structured_decomp_funcs}
\begin{gathered}
  f = f_S + f_R, \quad \text{ where } f_S = \sum \nolimits_{i=1}^{\poly(1/\varepsilon)} c_i  h_i \,\,  \text{ with } \,\, h_i \in \calC, \\ 
  \text{and } \max_{h \in \calC} \langle f_R, h \rangle < \varepsilon.
\end{gathered}
\end{equation}
The structured part $f_S$ is then a sum of few functions from $\calC$ and the unstructured part $f_R$ can be viewed as being pseudorandom with respect to $\calC$. However, this is only an existential result and is non-constructive. Algorithmic results are however known for particular $\calC$. For example, when $\calC = \{(-1)^{\alpha \cdot x}: \alpha \in \{0,1\}^n\}$ is the set of parities, the Goldreich-Levin algorithm~\cite{goldreich1989decomp} allows us to find $f_S$ as a sum of $O(1/\varepsilon^2)$ many parities, in polynomial time. The residual $f_R$ has correlation at most $\varepsilon$ with any character (or low $U^2$ norm).
When $\calC$ is the set of quadratic phase polynomials, the quadratic Goldreich-Levin theorem of Tulsiani and Wolf~\cite{tulsiani2014quadratic} (making~\cite{green2006montreal, gowers2010true} constructive) finds $f_S$ as a sum of $2^{\poly(1/\varepsilon)}$ many functions in $\calC$ and where the residual $f_R$ has $< \varepsilon$ correlation with any quadratic or low $U^3$ norm\footnote{The residual involves another function $g$ which satisfies $\|g\|_1 \leq \varepsilon$}. Their algorithm for finding $f_S$ runs in $\poly(n,2^{\poly(1/\varepsilon)})$ time. Recently, an improved $\poly(n,1/\varepsilon)$-time algorithm was given for learning $f_S$ as a sum of $\poly(1/\varepsilon)$ many quadratics~\cite{adgg2026marton}. 

\paragraph{Quantum stabilizer Fourier analysis.}
Inspired by these results for Boolean functions and particularly quadratic Fourier analysis, we seek to obtain algorithmic structured decompositions of quantum states where the structure is now described by stabilizer states. This has some precedence. To understand the classical simulability of quantum states and circuits, Bravyi et al.~\cite{bravyiSimulationQuantumCircuits2019} introduced the concept of \emph{stabilizer-rank decompositions} where a state $\ket{\psi}$ has stabilizer rank $k$ if it is a linear combination of $k$ many stabilizer states. However, the stabilizer rank can be generally $2^n$~\cite{lovitz2022new}, motivating weaker decompositions in the spirit of the weak regularity lemma and quadratic Fourier analysis.

The mathematical foundations for such results go back to work by Lov\'asz and Szegedy~\cite{lovasz2007szemeredi} who established a general regularity lemma on a Hilbert space $\mathcal{H}$. For $\eps>0$ and a given model class $\calC \subset \mathcal{H}$, they showed that one can decompose any $f\in \mathcal{H}$ into a linear combination of $1/\eps^2$ many elements in $\calC$, plus a residual vector that has normalized correlation at most $\varepsilon$ with any element in $\calC$. Instantiating this for $\calC$ being the class of stabilizer states, we then obtain that any state $\ket{\psi}$ can be expressed as
\begin{equation}\label{eq:stab_decompositions}
\begin{gathered}
  \ket{\psi} = \underbrace{\sum\nolimits_{i=1}^{\poly(1/\varepsilon)} \beta_i \ket{\phi_i}}_{\text{structured}} + \underbrace{\alpha |{\phi^\perp}\ra}_{\text{unstructured}}, \\ 
  \text{where } \ket{\phi_i} \text{ are stabilizers and } \alpha \cdot \calF_{\calS}(|{\phi^\perp}\ra) < \varepsilon.
\end{gathered}
\end{equation}
The residual state $|{\phi^\perp}\ra$ above describes the unstructured part of $\ket{\psi}$ and is promised to have low stabilizer fidelity (or is pseudorandom with respect to $\Stab(n)$). This only comments on the existence of structured decompositions. For applications in quantum computing, however, it would be desirable to make this algorithmic. It was shown in \cite{ad2026tomoextent} that such structured decompositions can also be learned for model classes $\calC$ of states which are succinctly classically describable, have an agnostic tomography algorithm available, and for which state-preparation unitaries can be determined efficiently. 
Beyond stabilizer states, such model classes include high stabilizer-dimension states, product states and MPS states. In \cite{ad2026tomoextent}, the authors give a boosting framework to learn structured decompositions of the form of Eq.~\eqref{eq:stab_decompositions} given access to copies of states $\ket{\psi}$, inspired by the classical boosters of \cite{feldman2009agnostic,tulsiani2014quadratic}. The time complexity of the resulting algorithm inherits the time complexity of the agnostic learner. Thus, a structured stabilizer decomposition of Eq.~\eqref{eq:stab_decompositions} can be learned in $\poly(n,1/\varepsilon)$-time using the self-correction protocol discussed earlier. Overall, these results can then be interpreted as an \emph{algorithmic quantum state regularity lemma}. For algorithmic details, the interested reader is referred to~\cite{ad2026tomoextent}.

\paragraph{Implications.} 
To describe applications of learning structured stabilizer decompositions, we introduce another useful notion of compact stabilizer structure in a quantum state $\ket{\psi}$: the \emph{stabilizer extent} \cite{bravyiSimulationQuantumCircuits2019} which is the minimal $\ell^1$-norm of the coefficients over all stabilizer decompositions of $\ket{\psi}$.

It turns out that the structured part $\ket{\phi} \propto \sum_i \beta_i \ket{\phi_i}$ in Eq.~\eqref{eq:stab_decompositions} can be used as a mimicking state to predict fidelity of $\ket{\psi}$ with states $\ket{\varphi}$ that have stabilizer extent at most $\xi$ i.e., $|\la \varphi | \phi \ra|$ is close to $|\la \varphi | \psi \ra|$. Moreover, when the input state $\ket{\psi}$ itself is promised have bounded stabilizer extent $\leq \xi$, then $\ket{\phi}$ accomplishes state tomography up to infidelity $\varepsilon > 0$. These protocols run in $\poly(n,\xi/\varepsilon)$-time due to the runtime of the algorithmic decomposition~\cite{adgg2026marton}.

\section{From quantum computing to additive combinatorics and classical algorithms}
\label{sec:apfr}

We saw in \Cref{sec:stab} that tools from quadratic Fourier analysis can be employed towards quantum computational tasks such as testing the stabilizer fidelity of quantum states and learning their stabilizer structure.
This section is dedicated to the converse direction:
how ideas from the stabilizer formalism in quantum computation can be used to gain new insights in quadratic Fourier analysis, contributing both to algorithmic aspects of this field and to new conceptual ideas.

In order to understand this, we first have to take a better look into the Gowers $U^3$ norm.
Recall that the linear structure of a function is encoded in its large Fourier coefficients:
$f$ is linearly biased in direction $b\in \F_2^n$ iff its Fourier coefficient
$|\widehat{f}(b)| = \big|\E_{x\in \F_2^n} f(x)(-1)^{b\cdot x}\big|$
is suitably large.
Turning to the quadratic setting, if a function~$f$ is quadratically structured, then it is intuitive that its (multiplicative) derivatives $\Delta_af$ should be linearly biased, and thus have some large Fourier coefficient.
This leads to a key observation of Gowers:
the ``quadratic structure'' of a function is encoded in the large Fourier coefficients of its multiplicative derivatives.
This fact is reflected in the easily-checked identity
\begin{equation} \label{eq:U3L4}
    \|f\|_{U^3}^8 = \E_{a\in \F_2^n} \sum_{b \in \F_2^n} |\widehat{\Delta_a f}(b)|^4,
\end{equation}
which provides the starting point for Gowers's original work on the $U^3$-inverse theorem \cite{Gowers98}.\footnote{The original setting in Gowers's work is the cyclic group $\Z_N$, where an analogous identity holds.}

The discussion above naturally leads one to consider the \emph{spectral set}
$$\mathrm{Spec}_{\gamma}(f) := \big\{(a,b) \in \F_2^{2n}:\: |\widehat{\Delta_a f}(b)| \geq \gamma \big\}$$
(for some appropriate threshold $\gamma>0$), which then encodes the quadratic structure of~$f$.
The size of the spectral set can be viewed as a proxy for the $U^3$ norm of~$f$:
on the one hand, if $\|f\|_2 \leq 1$ and $\|f\|_{U^3} \geq \tau$, then $|\mathrm{Spec}_{\tau^4/2}(f)| \geq (3\tau^8/4)\cdot 2^n$ (this follows from identity~\eqref{eq:U3L4} and Parseval's identity);
on the other hand, it immediately follows from identity~\eqref{eq:U3L4} that
$$\|f\|_{U^3}^8 \geq \gamma^4 \frac{|\mathrm{Spec}_{\gamma}(f)|}{2^n} \quad \text{for all $\gamma>0$.}$$
The main part of the argument in the proof of the inverse theorem is to show that the spectral set is ``linearly structured'' in an appropriate sense, which then allows one to ``integrate'' the linear bias of the derivatives $\Delta_af$ into a quadratic bias for~$f$.
As it turns out, the appropriate sense in which the spectral set is linearly structured can be better understood using the stabilizer formalism of quantum theory.

\subsection{A change of perspective}
\label{sec:symplectic}

There is a useful reformulation of the $U^3$ norm in terms of Weyl operators (introduced in Section~\ref{sec:stab}) which highlights its connection to the stabilizer formalism.
In our present notation, for $a,b\in \F_2^n$, the Weyl operator $W_{(a,b)}$ acts by $f(x) \mapsto i^{|a_1b_1|+\dots+|a_nb_n|} (-1)^{b\cdot x} f(x+a)$, where $|\cdot|: \F_2 \to \{0,1\}$ is the natural identification map.
From this expression, one easily sees that $|\langle f,\, W_{(a,b)}f\rangle| = |\widehat{\Delta_af}(b)|$;
combining with~\eqref{eq:U3L4}, we conclude that
$$\|f\|_{U^3}^8 = \frac{1}{2^n} \sum_{u\in \F_2^{2n}} |\langle f,\, W_{u}f\rangle|^4.$$
The expression on the right, when interpreted for quantum states, is the \emph{stabilizer purity}\footnote{This is related to the more well-known notion of \emph{stabilizer R\'enyi entropy} $M_2(\ket{\psi})$ by taking the logarithm.}
of the quantum state whose amplitudes are given by~$f$.
This rewriting of the $U^3$ norm serves to clarify both its connection to stabilizer states and why $L^2$ -- rather than $L^\infty$ -- is its natural analytic space
(note that the right-hand side involves only inner products and actions by unitary transformations).

In a similar way, the definition of the spectral set can be rewritten as
$$\mathrm{Spec}_{\gamma}(f) = \big\{u \in \F_2^{2n}:\: |\langle f,\, W_uf\rangle| \geq \gamma\big\}.$$
Given how the indices of Weyl operators are naturally viewed in the symplectic vector space $\Vcal = (\F_2^{2n},\, [\cdot,\cdot])$, this leads us to interpret $\mathrm{Spec}_{\gamma}(f)$ as a subset of~$\Vcal$ as well.
This view in turn clarifies the sense in which the spectral set has to be ``linearly structured'' for the function~$f$ to be quadratically structured:
$f$ is quadratically biased iff $\mathrm{Spec}_{\gamma}(f)$ intersects a positive fraction (depending on~$\gamma$) of some Lagrangian subspace $L\leq \Vcal$.
As we will see later on, this intersected Lagrangian~$L$ will help determine a stabilizer state that correlates well with~$f$.

While it is possible to keep working with the spectral set $\mathrm{Spec}_{\gamma}(f)$ for some suitably chosen value of~$\gamma$,\footnote{This is (essentially) the approach pioneered by Gowers \cite{Gowers98} and later refined by Samorodnitsky \cite{Samorodnitsky07} and by Green and Tao \cite{GreenTao08}.}
our ideas can be made more natural and precise by considering a ``smoother'' measure for the intersection size $|\mathrm{Spec}_{\gamma}(f)\cap L|/2^n$, which does not require one to specify~$\gamma$ in advance.
This is done using the \emph{characteristic distribution} of~$f$, which is the probability distribution~$P_f$ on~$\F_2^{2n}$ where
$$P_f(a,b) \propto |\langle f,\, W_{(a,b)}f\rangle|^2 = |\widehat{\Delta_a f}(b)|^2 \quad \text{for $a, b\in \F_2^n$.}$$
The characteristic weight $P_f(L)$ of a Lagrangian subspace $L\leq \Vcal$ may be seen as a smoother measure of the intersection size $|\mathrm{Spec}_{\gamma}(f)\cap L|/2^n$, and it provides a natural bridge between the~$U^3$ norm of~$f$ and its maximal correlation with a stabilizer state: we have
\begin{equation} \label{eq:Lag_weight}
    \max_{\phi\in \Stab(\F_2^n)} \bigg(\frac{|\langle f,\, \phi\rangle|}{\|f\|_2}\bigg)^4 \leq \max_{\text{$L$ Lagrangian}} P_f(L) \leq \bigg(\frac{\|f\|_{U^3}}{\|f\|_2}\bigg)^4.
\end{equation}
(This is proven in \cite[Section~2.7]{CBADG26}.) Given the $U^3$-inverse theorem we saw in the last section, it follows that the maximum $P_f$-weight of a Lagrangian subspace is polynomially related to $\|f\|_{U^3}/\|f\|_2$.

Crucially, knowing a Lagrangian of high $P_f$-weight provides significant information about a stabilizer state that correlates well with~$f$.
Indeed, stabilizer states are naturally associated with Lagrangian subspaces:
a function $\phi: \F_2^n \to \C$ is a stabilizer state iff $|\langle \phi,\, W_u\phi\rangle| \equiv \one_L(u)$ for some Lagrangian $L = \Lcal(\phi) \leq \Vcal$.
The correlation $|\langle f, \phi\rangle|$ turns out to be tightly connected to the characteristic weight of its associated Lagrangian:
\begin{equation} \label{eq:stab_corr}
\begin{gathered}
  \max_{\phi:\: \Lcal(\phi)=L} \bigg(\frac{|\langle f,\, \phi\rangle|}{\|f\|_2}\bigg)^4 \leq P_f(L) \leq \max_{\phi:\: \Lcal(\phi)=L} \bigg(\frac{|\langle f,\, \phi\rangle|}{\|f\|_2}\bigg)^2 \\ 
  \text{for all $L\leq \Vcal$ Lagrangian.}
\end{gathered}
\end{equation}
This helps explain why stabilizer states are the ``correct'' quadratic objects associated with the $U^3$ norm, and why symplectic concepts naturally appear:
isotropy is essential for allowing the linear structure of multiplicative derivatives $\Delta_af$ to be integrated.

While the discussion above was directly inspired by notions in quantum information theory, it is interesting to note that a few aspects had implicitly appeared in the literature before the quantum connection was discovered.
For instance, Green and Tao's original $U^3$-inverse theorem over~$\F_p^n$ \cite[Theorem~2.3]{GreenTao08} first establishes correlation of~$f$ with a stabilizer state, which is then (using the assumption $\|f\|_\infty \leq 1$) upgraded into correlation of~$f$ with a quadratic phase function.
Moreover, they noticed the importance of isotropy in the context of the $U^3$-inverse theorem, and speculated there should be a closer connection between quadratic Fourier analysis and aspects of symplectic geometry.
As briefly exposed here (and in more detail in \cite[Section~2]{CBADG26}), the stabilizer formalism language is particularly well suited to better understand this connection.

Finally, we remark on another curious link between concepts in quadratic Fourier analysis and in quantum computation, which comes from the study of \emph{symmetries}.
It is often the case in mathematics that understanding the symmetries of an object provides a powerful route to understanding the object itself.
In the case of the $U^3$ norm, which is naturally inserted on $L^2$-space, the symmetries are given by unitary transformations on~$L^2$ that preserve the value of the $U^3$ norm.
It turns out that these symmetries correspond precisely to \emph{Clifford unitaries}, which play an important role in quantum computation and quantum error correction -- and which will appear again in the next section.
Given the well-known connection between the Clifford group and the symplectic group, this also provides a link between quadratic Fourier analysis and concepts in symplectic geometry;
see \cite[Section~2.6]{CBADG26}.

\subsection{The Quadratic Goldreich--Levin algorithm}
\label{sec:QGL}

We next turn to algorithmic aspects of additive combinatorics:
rather than proving that some mathematical structure exists, we wish to develop an algorithm that \emph{efficiently finds} that structure.
In this subsection we will focus on the polynomial $U^3$-inverse theorem, whose algorithmic task we call the PGI problem (for ``Polynomial Gowers Inverse''):

\smallskip
\noindent
\textbf{PGI problem:}
Given query access to a function $f: \F_2^n \to [-1,1]$ with $\|f\|_{U^3} \geq \tau$, find in $\poly(n)$ time a quadratic function $q: \F_2^n \to \F_2$ such that $|\E_{x\in\F_2^n} f(x) (-1)^{q(x)}| \geq \poly(\tau)$.
\smallskip

Note that the input function~$f$ has size $\Theta(2^n)$, while we wish our algorithm to run in time $\poly(n)$.
This is the reason why we need query access: an efficient way of encoding the input where one ``cheaply'' evaluates~$f$ at any given point $x\in \F_2^n$ (at the cost of one query and unit time).

A problem of this kind was first considered by Tulsiani and Wolf \cite{tulsiani2014quadratic}, who designed such an efficient algorithm whose output~$q$ satisfies the weaker guarantee $|\E_{x\in\F_2^n} f(x) (-1)^{q(x)}| \geq 2^{-\poly(1/\tau)}$.
They called it a ``Quadratic Goldreich--Levin algorithm'', in analogy with the celebrated Goldreich--Levin algorithm that efficiently learns the (linear) Fourier structure of a function.
This work was later built upon by Ben-Sasson, Ron-Zewi, Tulsiani and Wolf \cite{BenSassonRonZewiTulsianiWolf14}, who obtained the stronger guarantee $|\E_{x\in\F_2^n} f(x) (-1)^{q(x)}| \geq 2^{-\poly(\log(1/\tau))}$.
Both of these algorithms operate by making constructive each step in the proofs of the $U^3$-inverse theorem that were known at the time, and the bounds obtained reflected the then-current state of the art.
A similar strategy, however, seems harder to implement for the recent proof in \cite{GowersGreenMannersTao25}, which relies on information-theoretic techniques.

In \cite{CBADG26}, the authors solved the PGI problem using a different approach altogether, inspired by the connection between the $U^3$-inverse theorem and the task of stabilizer testing given in \Cref{sec:stab}.
This connection suggests a different way in which to efficiently encode the input function~$f$:
consider it as giving the amplitudes of an $n$-qubit quantum state!
Such an encoding gives rise to a quantum state~$\ket{\psi_f}$ of Gowers norm at least~$\tau$, which must then have inner product at least $\poly(\tau)$ with some stabilizer state~$\ket{\phi}$.
This naturally gives rise to the following ``quantum'' version of the PGI problem:

\smallskip
\noindent
\textbf{Quantum PGI problem:}
Given copies of an $n$-qubit quantum state~$\ket{\psi}$ with $\|\ket{\psi}\|_{U^3} \geq \tau$, find in $\poly(n)$ (quantum) time a stabilizer state~$\ket{\phi}$ such that $|\braket{\phi}{\psi}| \geq \poly(\tau)$.
\smallskip

The central difference between these two versions of the PGI problem is the analytic space they are inserted in:
the first version is inserted in~$L^\infty$ while the second is in~$L^2$.
This gives rise to a difference in input (query access to a bounded function vs unit vectors in a Hilbert space), in output ($L^\infty$-extremizers of~$U^3$ vs $L^2$-extremizers) and in computational model (classical vs quantum).
In other words, they represent the same algorithmic problem adapted to their respective analytic settings.

The reason why this change in perspective is useful is that it allows one to use new ideas and methods coming from quantum theory, which may at first seem unrelated to the combinatorial PGI problem.
Moreover, the Quantum PGI problem is (implicitly) a well-studied task in quantum learning theory:
it essentially amounts to learning a stabilizer state that has near-maximal overlap with a given quantum state, a task known as \emph{agnostic tomography} of stabilizer states.
Following a series of works on this problem, Chen, Gong, Ye and Zhang \cite{ChenGongYeZhang25} recently provided an efficient quantum algorithm for the agnostic tomography task, thus implicitly solving the Quantum PGI problem as well.

Realising this connection, the authors in \cite{CBADG26} worked to translate their quantum learning algorithm into an efficient \emph{classical} algorithm for the original PGI problem.
This can be seen as a process of de-quantization of a quantum algorithm, although of a more subtle kind:
the de-quantized algorithm is intended to solve a different (but related) problem.
In addition to the new techniques brought to the field of combinatorial algorithms, this work has also brought new conceptual ideas and a different point of view on quadratic Fourier analysis -- some of which we have covered in \Cref{sec:symplectic}.

We proceed to give a brief outline of the algorithm, starting with the mathematical ideas that underlie it.
This algorithm operates on the standard symplectic vector space $\Vcal = (\F_2^{2n},\, [\cdot,\cdot])$.
As we saw in \Cref{sec:symplectic}, the quadratic structure of a function $f: \F_2^n \to \C$ is somehow reflected on a Lagrangian subspace $L\leq \Vcal$ having high characteristic weight $P_f(L)$.
This Lagrangian~$L$ determines (scalar multiples of) an orthonormal basis of stabilizer states: namely, those functions~$\phi$ such that $|\langle \phi,\, W_u\phi\rangle| = \one_L(u)$ for all $u\in \Vcal$.
By \Cref{eq:stab_corr}, it follows that one such stabilizer state~$\phi$ must have high correlation with~$f$.
Finally, if the original function~$f$ is $L^\infty$-bounded, one can show that any stabilizer state that correlates well with~$f$ can be ``rounded'' to a quadratic phase function $(-1)^q$ without losing much in terms of correlation.

These ideas inform our algorithmic strategy, starting from a function $f: \F_2^n \to [-1,1]$ with $\|f\|_{U^3} \geq \tau$:
\begin{itemize}
    \item[1.] Find a Lagrangian subspace $L\leq \Vcal$ with high characteristic weight:
    $P_f(L) \geq \poly(\tau)$.
    Such a Lagrangian exists due to the Polynomial Gowers Inverse theorem and \Cref{eq:Lag_weight}.
\end{itemize}

\noindent
This is the central step of the algorithm.
The intuition here is that, since $P_f(L)$ is large, one might find a basis for~$L$ by sampling many times from~$P_f$ and keeping only vectors whose pairwise symplectic inner product is zero (an idea first implemented in \cite{grewalImprovedStabilizerEstimation2024}).
This intuition can be transformed into an \emph{efficient} algorithm using three key ideas:
$(i)$ a ``boosting'' argument that makes it easier to sample elements from~$L$ after randomly projecting~$f$ onto suitable Weyl eigenspaces;
$(ii)$ an ``uncertainty principle'' that relates $P_f$-weight with isotropy, providing an efficient way to decide which of the sampled vectors to keep for the desired basis;
$(iii)$ a way to efficiently sample from a suitable distribution closely related to~$P_f$.
The details are given in \cite[Section~6]{ChenGongYeZhang25} (for the quantum setting) and \cite[Section~3]{CBADG26} (for the classical setting).

\begin{itemize}
    \item[2.] Among all stabilizer states in the orthonormal basis determined by~$L$, find one that maximizes the correlation with~$f$.
    For such a stabilizer state~$\phi$, \Cref{eq:stab_corr} establishes that $|\langle f, \phi\rangle| \geq \poly(\tau)$.
\end{itemize}

\noindent
In the quantum setting, this can be done probabilistically (and efficiently) by measuring in the orthonormal basis determined by~$L$.
In the classical setting, on the other hand, this step essentially amounts to (linear) Fourier analysis to determine the optimal ``linear part'' of~$\phi$ from among all relevant stabilizer states.
This can be done with help from the original Goldreich--Levin algorithm.

\begin{itemize}
    \item[3.] Find a quadratic function $q: \F_2^n \to \F_2$ that ``matches'' the phase of~$\phi$, and which satisfies
    $$|\E_{x\in  \F_2^n} f(x) (-1)^{q(x)}| = |\langle f, (-1)^q \rangle| \geq |\langle f, \phi\rangle|^2/\sqrt{2}.$$
\end{itemize}

\noindent
This step is only relevant in the classical setting.
Recall that stabilizer states essentially amount to a quadratic phase function $(-1)^{p(x)}$ supported on an affine subspace -- up to some normalizing factor $\sqrt{2^d}$ and a linear-like modulation $i^{\ell(x)}$ on the fourth-roots of unity.
If one randomly extends the domain of the quadratic part~$p$ to the whole space~$\F_2^n$, on average the correlation with~$f$ does not change;
we thus obtain a randomized quadratic function~$p'$ such that
$|\langle f,\, (-1)^{p'} i^{\ell}\rangle| \geq 2^{-d/2} |\langle f, \phi\rangle|$
in expectation.
It is not hard to show that the normalizing factor~$2^{d/2}$ is at most $\|f\|_\infty/|\langle f, \phi\rangle|$, from which we conclude that
$|\langle f,\, (-1)^{p'} i^{\ell}\rangle| \geq |\langle f, \phi\rangle|^2$
(using the assumption $\|f\|_\infty \leq 1$).
Finally, it is possible to replace the fourth-root modulation~$i^{\ell(x)}$ by a quadratic phase~$(-1)^{r(x)}$ while losing at most a $\sqrt{2}$-factor in correlation, from which we obtain the claimed inequality for $q = p'+r$.
By Step~$2$, it follows that $|\E_{x\in  \F_2^n} f(x) (-1)^{q(x)}| \geq \poly(\tau)$, as wished.

\medskip

We note that a more detailed analysis of the algorithm outlined above guarantees that the output is essentially optimal, rather than merely polynomially strong.
In the classical setting, this means that we obtain a ``quadratic Fourier coefficient'' $q: \F_2^n \to \F_2$ that is $\eps$-maximal:
$$|\E_{x\in  \F_2^n} f(x) (-1)^{q(x)}| \geq \max_{\text{$p$ quadratic}} |\E_{x\in  \F_2^n} f(x) (-1)^{p(x)}| - \eps$$
in time that is polynomial in~$n$ (and quasipolynomial in~$1/\eps$) \cite[Theorem~1.4]{CBADG26}.
This algorithm may then be regarded as an ``optimal'' version of the Quadratic Goldreich--Levin algorithm introduced by Tulsiani and Wolf \cite{tulsiani2014quadratic}, which was only made possible by the connection to quantum learning theory.

\subsection{An algorithmic Polynomial Freiman--Ruzsa theorem}
\label{sec:APFRalgo}

The $U^3$-inverse theorem does not live in mathematical isolation.
In fact, it is tightly connected to a central combinatorial result -- or rather, an \emph{equivalence class} of results -- known as the Polynomial Freiman--Ruzsa theorem.
Let us now turn to this theorem and its algorithmic aspects.

Intuitively, the Polynomial Freiman--Ruzsa (PFR) theorem establishes an equivalence between combinatorial and algebraic notions of approximate subgroup structure, with only a polynomial loss in parameters.
In its original form, it concerns sets $A\subseteq \F_2^n$ that do not expand too much under set addition:
we have $|A+A| \leq K|A|$, where $A+A := \{a+a':\: a, a'\in A\}$ and~$K$ is much smaller than~$|A|$
(usually regarded as a large constant).
This can be seen as a combinatorial notion of approximate subgroup, as closure under set addition is what characterizes subgroups, and having small ``doubling constant'' $|A+A|/|A|$ is a natural combinatorial relaxation of this condition.
The PFR theorem establishes a structural characterization of sets~$A$ with small doubling constant~$K = |A+A|/|A|$:
they can be covered by $\poly(K)$ cosets of a subspace $V\leq \F_2^n$ which is no larger than~$A$ itself.

This result was originally posed as a conjecture by Marton, as reported by Ruzsa \cite{Ruzsa99} in 1999.
It then swiftly rose in prominence, as it was realized that this conjecture lies at the heart of various other interesting then-conjectural results relating notions of approximate structure in the combinatorial and algebraic settings.
For instance, it was shown by Ruzsa (as reported by Green \cite{Green05}) that it is equivalent to a structural characterization of approximate Freiman homomorphisms, and to a strong rigidity result for high-dimensional linear maps.
It was later proved independently by Green and Tao \cite{GreenTao10} and by Lovett \cite{Lovett12} that PFR is equivalent to having polynomial bounds in the Gowers $U^3$-inverse theorem!

Despite intense research on this conjecture, PFR only earned its status as a theorem in 2023, by work of Gowers, Green, Manners and Tao \cite{GowersGreenMannersTao25}.
Their methods significantly deviated from previous approaches, being based on entropy-minimization techniques rather than combinatorial techniques.
Thanks to the aforementioned equivalence, this same work also obtained a proof for the polynomial $U^3$-inverse theorem over~$\F_2^n$. 

In \cite{CBADG26}, by contrast, the authors used this equivalence in the \emph{opposite direction} to provide an algorithmic bridge linking PGI to PFR.
By making algorithmic each step in the combinatorial proof of equivalence between those results, the authors obtained efficient algorithms for the various equivalent formulations of the PFR theorem.
As such, this work may be seen as providing a general algorithmic framework for efficiently finding and manipulating quadratic structure -- a framework that fundamentally relies on the connection to quantum learning theory and the stabilizer formalism.
This provides a particularly beautiful illustration of how ideas originating in quantum computing can lead to unforeseen advances in the fields of combinatorics and classical algorithms.

\section{Non-commutative higher-order Fourier analysis}
\label{sec:non-comm}

The problem of stabilizer testing (see Section~\ref{sec:stab}) motivates generalizations of quadratic Fourier analysis where the typical space $L^\infty$ used in combinatorics is replaced by the natural space for quantum computation, the Hilbert space~$L^2$.
We can speak of generalization because $L^\infty \subseteq L^2$ (e.g., uniform superpositions are special cases of general quantum states). 
As argued in Section~\ref{sec:apfr}, the Hilbert space is in fact a more natural analytic space for quadratic Fourier analysis.
Surprisingly, the combinatorial $L^\infty$ inverse theorem for the $U^3$ norm can be generalized to the Hilbert space setting (see Section~\ref{sec:u3l2inv}).\footnote{Although the $L^{2}$-inverse theorem for the $U^3$ norm is formally stronger than the combinatorial~$L^\infty$-based inverse theorem, they turn out to be  qualitatively equivalent~\cite{mt2025testing}.}
Given the important application of this result to stabilizer testing, it is natural to wonder whether the known combinatorial inverse theorems for higher-order uniformity norms~\cite{BergelsonTaoZiegler2010,TaoZiegler:2010, TaoZiegler:2012} have analogues in Hilbert spaces.

Unfortunately, Hilbert spaces seem to disappear from view when one moves from $U^3$ to $U^k$ for $k\geq 4$.
An indication of this is that the critical value of $p_k$ such that the inequality $\|f\|_{U^k} \leq \|f\|_{L^{p_k}}$ holds increases strictly with~$k$~\cite{eisner2012large}.
For instance, while $p_3 = 2$, it turns out that $p_4 = 16/5$.
It is presently unclear what role cubic Fourier analysis could play in the theory of quantum states.

That being said, the inclusion $L^\infty \subseteq L^2$ is not the only way Hilbert spaces appear.
Taking a page from the functional analysis literature, a natural way to lift ``classical'' results into the quantum realm is to use the fact that $L^\infty$ embeds isometrically into the diagonal of the space of bounded operators on a Hilbert space (i.e., matrices in the finite-dimensional setting considered in this survey). 
In particular, if we associate functions on a finite group~$G$ with points in the vector space~$\C^G$, then the embedding $\C^G \hookrightarrow \Diag(\C^{G}) \subseteq \C^{G\times G}$ turns $\{-1,1\}$-valued functions into unitary matrices.
This embedding naturally leads to two possible non-commutative extensions of higher-order Fourier analysis:

\begin{enumerate}
    \item A first option, for $G = \F_2^n$, is to fill out all diagonal entries, giving matrices $U\in \C^{2^n\times 2^n}$. The uniformity norms then give norms on the diagonal matrices $\Diag(f)$, and a question that arises is how to extend these in a consistent way to the entire matrix space.
    This was done by Bu, Gu and Jaffe~\cite{buQuantumHighOrderAnalysis2025} in a way that connects to the Clifford hierarchy.
    In particular, their Pauli uniformity norm of order~$k$, or $P^k$ norm\footnote{Referred to as quantum uniformity norms in~\cite{buQuantumHighOrderAnalysis2025}.}, restricts to the~$U^k$ norm on the diagonal and has the $(k-1)$-th level of the Clifford hierarchy as its set of unitary extremizers.

    \item A second option is to dilate each diagonal entry of the matrix space $\Diag(\C^G)$ to a larger block, giving  matrix-valued functions $f:G\to \C^{d\times d}$ for an integer $d \geq 1$.
    A natural  multiplicative derivative is then given by $\Delta_hf(x) = f(hx)f(x)^*$, and the corresponding norm by
    \begin{equation*}
        \|f\|_{U^k}^{2^k} = \Exp_{h_1,\dots,h_k,x\in G} |G|^{-1} \tr\big(\Delta_{h_1}\cdots\Delta_{h_k}f(x)\big).
    \end{equation*}
    This setting was considered by Gowers and Hatami~\cite{GowersHatami:2017} for finite groups~$G$ (with subsequent work by and Chiffre, Ozawa and Thom~\cite{ChiffreOzawaThom:2019}). 
    The unitary-matrix-valued functions with unit $U^2$ norm are precisely the affine representations of~$G$, while the extremizers of higher $U^k$ norms can be characterized in terms of Leibman polynomials~\cite{JamneshanThom:2026}.
    Gowers and Hatami also proved an inverse theorem for their $U^2$ norm, showing it implies correlation with an affine representation.
    This result has important applications in robust self-testing, where~$G$ is taken to be the $n$-qubit Pauli group~\cite{vidick:braiding}.
\end{enumerate}

It is important to note that, although we call these generalizations ``norms'' in analogy with the classical uniformity norms, it has not been proven that they satisfy the triangle inequality in general.

Jamneshan and \"{U}nal showed that the Pauli uniformity norms are special cases of the Gowers--Hatami norms~\cite{JamneshanUnal:2026}.
In particular, for any $M\in \C^{2^n\times 2^n}$, the \emph{Weyl-orbit map} $f_U:\F_2^{2n}\to \C^{2^n\times 2^n}$ given by $f(x) = W_xMW_x^*$ satisfies $\|f_U\|_{U^k} = \|U\|_{P^k}$.
They also showed that the Gowers–Hatami uniformity space can be decomposed into twisted copies of the Pauli uniformity space, further tying these two settings together.
In the remainder of this section we will focus on the simpler case of Pauli uniformity norms, where more is known about inverse theorems than is presently known for the Gowers--Hatami setting.

\subsection{Pauli uniformity norms}

The problem of finding natural norms on matrices that are truly non-commutative and reduce to the~$U^k$ norms for diagonal matrices of the form $\Diag(f)$ was considered in~\cite{buQuantumHighOrderAnalysis2025}.
To illustrate why their definition is a natural extension, we start by giving a slightly different perspective on the translation map appearing in the multiplicative derivative of functions.

The translation map $\tau_hf= f(\cdot + h)$ defines an ergodic action of $\F_2^{n}$ on the diagonal by $^*$-automorphisms
(ergodic here means that only constant functions are fixed by it).
Conjugation of $\C^{2^n\times 2^n}$ by Weyl operators defines a natural action $\alpha:\F_2^{2n}\to \mathrm{Aut}(\C^{2^n\times 2^n})$ given by $x\mapsto \alpha_x$, where $\alpha_x(U) = W_xUW_x^*$.
For $x = (a,b)$, the map $\alpha_x$ preserves the diagonal and acts on it by translation $f(\cdot)\mapsto f(\cdot + a)$.
Thus, $\alpha$ extends the translation map~$\tau_h$ along the embedding $h\mapsto (h,0)$.
Moreover, $\alpha$ can be shown to be the essentially unique ergodic action of~$\F_2^{2n}$ on $\C^{2^n\times 2^n}$ by $^*$-automorphisms (ergodic now means that it fixes only multiples of the identity matrix) and restricts to translations on the diagonal.
As such, $\alpha$ may be seen as a generalization of translation to matrices.
This gives rise to the non-commutative version of the multiplicative derivative which, in analogy with $\Delta_hf = \tau_h(f)\overline{f}$, is defined by
$$\Delta_xU = \alpha_x(U)U^* =  W_xUW_x^*U^*.$$

The order-$k$ Pauli uniformity norm of~$U$ is then given by
\begin{equation*}
    \|U\|_{P^k}
    =
    \Big(\Exp_{x_1,\dots,x_k\in\F_2^{2n}} 2^{-n} \tr \Delta_{x_k}\cdots\Delta_{x_1}U\Big)^{\frac{1}{2^k}}.
\end{equation*}
The nomenclature ``norm'' was introduced by Bu, Gu and Jaffe for this quantity; they show that these are indeed norms for~$k\in \{2,3\}$ (and a seminorm for~$k = 1$), and posed as an open problem to show that this extends to larger~$k$.
It is an easy exercise to show that for any function $f:\F_2^n\to \C$ and every $k\geq 1$, it holds that $\|\Diag(f)\|_{P^k} = \|f\|_{U^k}$.
The Pauli uniformity norms thus give proper extensions of the Gowers uniformity norms.

These norms also have a number of basic properties in common with the $U^k$ norms.
For instance, if $U$ is unitary, then $\|U\|_{P^k} \leq 1$, and we have the nesting relations $\|U\|_{P^1} \leq \|U\|_{P^2}\leq \cdots$ and
\begin{equation*}
    \|U\|_{P^{k+1}}^{2^{k+1}}
    =
    \Exp_x\|\Delta_x U\|_{P^k}^{2^k}.
\end{equation*}
The relation between the $U^2$ norm and Fourier analysis also generalizes to the $P^2$ norm:
if one defines the Pauli--Fourier transform of a matrix~$U \in \C^{2^n\times 2^n}$ by $\widehat{U}(x) = \langle W_x, U\rangle$,
where $\langle A,B\rangle = 2^{-n}\tr(A^*B)$ denotes the normalized trace inner product, then
\begin{equation}\label{eq:P2Four}
    \|U\|_{P^2}^4 = \sum_{x\in \F_2^{2n}} \big|\widehat{U}(x)\big|^4.
\end{equation}

\subsection{Extremizers of Pauli uniformity and the Clifford hierarchy}

The most interesting basic property of the Pauli uniformity  norms has to do with the classes of unitary matrices they characterize.
Define the set of unitary extremizers of the $P^{k+1}$ norms by
\begin{equation*}
    \mathcal E^{(k)} = \{U \in \mathcal U(\F_2^n) \mid \|U\|_{P^{k+1}} = 1\}.
\end{equation*}
Recall that stabilizer states can be characterized as the functions that satisfy $\|f\|_{U^3} = \|f\|_{L^2} = 1$.
The Pauli uniformity norms lead to a similar characterization of the Clifford hierarchy.

Recall that the Clifford group is the normalizer of the Heisenberg--Weyl group.
The Clifford group plays a fundamental role in quantum correction  and fault-tolerant computation.
It occupies the second level of a hierarchy in the $n$-qubit unitary group, introduced by Gottesman and Chuang in the context of teleportation-based quantum computation~\cite{gottesman1999teleportation}.
Define $\mathcal C^{(1)}$ to be the Pauli (Heisenberg--Weyl) group.
For $k\geq 2$, the $k$th level of the \emph{Clifford hierarchy} is given by
\begin{equation*}
    \mathcal C^{(k)} = \{U \mid UW_xU^*\in \mathcal C^{(k-1)}\: \text{for all $x\in \F_2^{2n}$}\}.
\end{equation*}
Observe that the Clifford group is~$\mathcal C^{(2)}$.
Since~$\mathcal C^{(3)}$ contains the $T$-gate, this gate set is already universal.
For $k\geq 2$, the $k$-th level of the Clifford hierarchy is precisely the set of unitary extremizers of the $P^{k+1}$ norm: $\mathcal C^{(k)} = \mathcal E^{(k)}$.
As such, not just the $P^3$ norm is relevant in quantum computation, in analogy with the $U^3$ norm for stabilizers, but all $P^k$ norms are related to sets of unitaries relevant in this context.

\subsection{Inverse theorems and property testing for the Clifford hierarchy}

A deeper problem of the Pauli uniformity norms is to determine how robustly they characterize the Clifford hierarchy.
In other words, this amounts to characterizing the approximate extremizers of the Pauli uniformity norms.
A natural guess would be that these approximate extremizers are given by unitary operators that correlate with elements from the appropriate Clifford hierarchy.
In the easier direction, we have the forward inequality: For any $n$-qubit unitary~$U$, it holds that
\begin{equation}\label{eq:forward}
    \max_{V\in \mathcal C^{(k)}}|\langle U,V\rangle|^2 \leq \|U\|_{P^{k+1}}.
\end{equation}

Inverse theorems typically come in two regimes: the ``1\% regime,'' where one considers functions or matrices whose uniformity norm is merely non-negligible (bounded away from zero), and the ``99\% regime'' where one only considers ``near-extremizers,'' which have uniformity norm $1 - \eps$ for some small tiny~$\eps>0$.
In the inverse direction, trivially, $\|U\|_{P^1}\geq \eps$ implies that $|\langle U,\Id\rangle| \geq \eps$.
Slightly less trivially, Parseval's identity combined with~\eqref{eq:P2Four} gives that for any unitary~$U$, we have
\begin{equation*}
    \max_{x\in \F_2^{2n}}|\langle U,W_x\rangle| \geq \|U\|_{P^2}^2.
\end{equation*}
This shows that both the 1\% and 99\% inverse theorems hold for the $P^1$ and $P^2$ norms.
In light of this and the known inverse theorems for the Gowers uniformity norms, it is natural to make two conjectures, posed in~\cite{buQuantumHighOrderAnalysis2025}:

\begin{conjecture}[1\% inverse theorem for the $P^k$ norms]\label{conj:1Pkinv}
For any $\eps > 0$ and integer $k\geq 3$, there exists $\delta>0$ such that, for any positive integer~$n$ and $n$-qubit unitary~$U$ satisfying $\|U\|_{P^k}\geq \eps$, it holds that $\max_{V\in \mathcal C^{(k-1)}}|\langle U,V\rangle| \geq \delta$.
\end{conjecture}

\begin{conjecture}[99\% inverse theorem for the $P^k$ norms]\label{conj:99Pkinv}
For any $\delta >0$ and integer $k\geq 3$, there exists $\eps>0$ such that, for any positive integer~$n$ and $n$-qubit unitary~$U$ satisfying $\|U\|_{P^k} \geq 1 - \eps$, it holds that $\max_{V\in \mathcal C^{(k-1)}}|\langle U,V\rangle| \geq 1-\delta$.  
\end{conjecture}

Currently the only nontrivial case for which Conjecture~\ref{conj:1Pkinv} is known to hold is $k = 3$.
This result is intimately connected to a line of research on Clifford testing, which we discuss next.

\subsubsection{1\% Clifford testing}
A non-commutative analogue of stabilizer testing is the problem of testing whether a black-box unitary operator is close to the Clifford group~$\mathcal C^{(2)}$.
In the context of property testing, a natural way to measure proximity to the Clifford group is in terms 
of the \emph{Clifford fidelity}, 
\begin{equation*}
\calF_{\mathrm{Cliff}}(U): = \max_{V\in\mathcal C^{(2)}}|\langle U,V\rangle|^2.
\end{equation*}
This bears close resemblance 
to the stabilizer fidelity used in stabilizer testing.
Say that~$U$ is \emph{$\eps$-far} from Clifford if $\calF_{\mathrm{Cliff}}(U)<1-\eps$, and \emph{$\eps$-close} otherwise. A quantum algorithm is a (one-sided) \emph{$\eps$-Clifford tester} if it accepts every Clifford unitary with probability at least~$2/3$ and rejects any unitary that is $\eps$-far from Clifford with probability at least~$2/3$. In general, a tester is some quantum circuit in which the black-box unitary~$U$ is applied (queried) as few times as possible.

The first Clifford testers were considered by Low~\cite{lowLearningTestingAlgorithms2009} and Wang \cite{wangPropertyTestingUnitary2011}. These testers rely on access to the unitary $U$ and its inverse $U^{*}$, giving $\poly(n/\eps)$- and $O(1/\eps^2)$-query $\eps$-testers, respectively.
Real-world considerations motivated the problem of finding inverse-free Clifford testers. 
A natural approach suggested by Gross, Nezami, and Walter~\cite{gross2021schur} is based on a close connection between stabilizer testing and Clifford-group testing.
Both problems involve testing against the second level of a polynomial-like hierarchy.
But the connection is stronger than this.
By concatenating the columns of a unitary~$U$ one obtains a vector (state) referred to as the Choi state of~$U$, denoted $\Phi(U)$.
The Choi state of any Clifford unitary is a stabilizer state. 

One might hope that running stabilizer testing on the Choi state~$\Phi(U)$ results in a Clifford tester.
This was confirmed in work of Hinsche et al.~\cite{hinsche2025cliffordtestingalgorithmslower}, which gave the first inverse-free tolerant Clifford tester with polynomial guarantees.
This result is based on the following two facts.
First, it turns out that $\|U\|_{P^3} = \|\Phi(U)\|_{U^3}$.
This implies via~\eqref{eq:forward} that the tester is complete:
since the acceptance probability of the stabilizer tester is a (polynomial) function of the~$U^3$ norm, the tester accepts unitaries having non-negligible Clifford fidelity with good probability.
The soundness analysis relies on a relation between stabilizer and Clifford fidelities, showing that they are polynomially related.
What is needed is that, if the Choi state $\Phi(U)$ of a unitary~$U$ has large stabilizer fidelity, then~$U$ has large Clifford fidelity.
More precisely, it can be shown that there is a Clifford unitary $V\in \mathcal C^{(2)}$ such that $|\langle \Phi(U),\Phi(V)\rangle| \geq 
\mathcal F_{\stab}\big(\Phi(U)\big)^6$.
Since the left-hand side lower bounds $F_{\Cliff}(U)$, together with the Hilbert space inverse theorem for the~$U^3$ norm, this simultaneously implies soundness of the tester and the case $k = 3$ of Conjecture~\ref{conj:1Pkinv}.
Surprisingly, Clifford testing can be done using only 4 queries to the black-box unitary, while stabilizer testing is known to require 6 copies of the unknown state~\cite{damanikMScThesisAfstudeerscriptie,gross2021schur}.

Unfortunately, there is no obvious analogue of the reduction to the commutative case for the~$P^4$ norm, and so it seems that a different approach is needed to establish a 1\% inverse theorem for this case.

\subsubsection{99\% testing higher levels}

While there is no 1\% inverse theorem known for the $P^4$ norm, and thus no corresponding property tester for the class~$\mathcal C^{(3)}$ in the low-agreement regime, a 99\% inverse theorem for the~$P^4$ norm is known to hold \cite{Bao:near-extremizers}.
The 99\% regime has a rich history in the theory of classical error correcting codes.
The problem was first considered in the context of property testing Reed--Muller codes~\cite{AlonRM}.
The ideas behind this family of testers were later adapted to the analytic setting of the Gowers uniformity norms by Eisner and Tao~\cite{eisner2012large}, leading to the special case of Conjecture~\ref{conj:99Pkinv} covering diagonal unitaries (also for more general abelian groups).

The overarching strategy in the commutative case is to proceed by induction on~$k$.
The details of the proof give a road map that can be used in the non-commutative setting of Conjecture~\ref{conj:99Pkinv}, but with an important caveat that forms the main obstacle to applying it when $k \geq 5$. 
To make the induction step work, crucial use is made of the assumption that~$\mathcal C^{(k-2)}$ is closed under multiplication.
This is true only up to~$k = 4$, which allows one to prove this case of Conjecture~\ref{conj:99Pkinv} \cite{Bao:near-extremizers}.
Indeed, while the Clifford group $\calC^{(2)}$ is indeed a group, the third level $\mathcal C^{(3)}$ contains the $T$-gate and Hadamard~$H$, while the matrix $HTH$ does not belong to any level of the Clifford hierarchy.
This creates a junction where non-commutativity seems to pose a fundamental barrier to classical proofs, and where new additive combinatorics tools may be needed.

\section{Sumsets and quantum average-case complexity}
\newcommand{\ALG}{\mathcal{A}}
\label{sec:bogo}

As we saw earlier, the notion of the sumset $A+A$ of a set $A \subseteq \F_2^n$ can be used to quantify the amount of \emph{approximate group structure} present in~$A$.
The Polynomial Freiman--Ruzsa theorem captures this by showing that sets that do not expand much under taking sumsets can be efficiently covered by translates of a subspace.

In this section, we will see a ``dual'' way in which the notion of sumsets is connected to approximate group structure, as captured by \emph{Bogolyubov-type lemmas}, which view the sumset as a local smoothing operator that generates linear structure. 
Unlike PFR, which assumes combinatorial structure (small sumsets) to extract algebraic structure (a subspace), Bogolyubov's lemma takes a dense set $A$ without any structural guarantee and tells us that, by smoothing $A$ via sumset operators, we can extract a large subspace.
The standard statement of Bogolyubov's lemma is given below, where $4A = A+A+A+A$ denotes the four-fold sumset of~$A$; its proof proceeds via a simple and elegant Fourier-analytic argument (see e.g. \cite{TaoVu2006}).

\begin{lemma}[Bogolyubov's lemma]
    For any subset $A \subseteq \F_2^n$ of density $|A|/2^n \geq \alpha$, there exists a subspace $V \subseteq 4A$ of dimension at least $n - \alpha^{-2}$.
\end{lemma}

Note that, by extremal combinatorics considerations, an arbitrary dense set in $\F_2^n$ may only contain an (affine) subspace of logarithmic dimension.
While trivially the (unbounded) span of $A$ is a subspace in itself, Bogolyubov's lemma tells us that it suffices to take a constant number of sums to infer the existence of a large linear subspace.

Analogously to the Polynomial Freiman--Ruzsa theorem, it is natural to ask whether the codimension of the subspace promised by Bogolyubov's lemma can be significantly reduced.
Considering the example where~$A$ is itself a subspace of density~$\alpha$, one sees that the codimension must be at least $\Omega(\log(1/\alpha))$.
We do not currently know any example that achieves a substantially better bound, and it is generally believed that $\Theta(\log(1/\alpha))$ should be possible -- a conjecture known as the \emph{polynomial Bogolyubov--Ruzsa conjecture}.
While this is still an important open problem, a result due to Sanders~\cite{Sanders12} gives quasi-polynomial bounds:
for any set $A \subseteq \F_2^n$ of size $\alpha \cdot \abs{\F_2^n}$, there exists a subspace $V \subseteq \F_2^n$ of dimension $\dim(V) \geq n - O(\log^4(1/\alpha))$ which is contained in $4A$.
The proof of the quasi-polynomial Bogolyubov--Ruzsa lemma is highly nontrivial, and we refer the interested reader to the survey \cite{lovett2015exposition}.

Next, we show how Bogolyubov's lemma can be used to boost a weak class of quantum algorithms into strong ones, thus proving results in quantum average-case complexity.
Later, we will proceed to discuss higher-order Bogolyubov-type theorems and their applications.

\subsection{Worst-case to average-case reductions for linear problems}
Average-case complexity is concerned with the hardness of computing a problem given a typical random input, as opposed to a worst-case input.
One of the most basic questions in this area is: under what conditions can an average-case algorithm be boosted to a worst-case algorithm?
In other words, for which functions~$f$ can an average-case algorithm $\ALG$ such that $\Pr_x[\ALG(x) = f(x)] \geq \alpha$ (for some given $\alpha > 0$) be transformed into a worst-case algorithm $\ALG'$ such that $\ALG'(x) = f(x)$ \emph{for every} input $x$, while only incurring a small increase in complexity?
Such transformations are called \emph{worst-case to average-case reductions}.

We will start by considering worst-case to average-case reductions for the natural class of \emph{linear problems}.
This class includes many important computational tasks such as polynomial evaluation, computing the discrete Fourier and various tasks for error correcting codes.
Formally, a linear problem over $\F_2^n$ is parametrized by a family of matrices $\{M_n\}_{n \in \N}$ where\footnote{More generally, the matrices $M_n$ might belong to $\F_2^{m\times n}$ for some parameter~$m$ depending on the input size~$n$. The results mentioned here can be easily extended to this more general case, but we focus on square matrices for simplicity of notation.}
$M_n \in\F_2^{n\times n}$ and, given input $x\in\F_2^n$, the goal is to output the matrix-vector product $M_n x$.
Throughout, we will consider \emph{uniform} algorithms (without advice), and denote by $M$ the matrix $M_n$ that corresponds to the dimension of the input vector.
As we will discuss below, such reductions are provably impossible for classical algorithms, and so we will focus on quantum algorithms.

Now, let $\ALG_M$ be an \emph{average-case} quantum algorithm for computing $Mx$, which is given standard oracle access to $x$ via a unitary $U_x\ket{j, z} = \ket{j, z \oplus x_{j}}$, for all indices $j\in [n]$ and $x\in\F_2^n$.
Suppose that $\ALG_M$ satisfies
    \begin{equation} \label{eq:avgcase}
        \Pr_{\substack{x}}[\ALG_M(x) = Mx]  =
        \E_{\substack{x}}\left[\norm{\Pi_{Mx}{\ALG_M} \ket{x}\ket{0}}^2\right] \geq \alpha\;,
    \end{equation}
where $\alpha>0$ and $\Pi_{Mx}$ is an orthogonal projection on the output register of $\ALG_M$ that indicates whether the algorithm outputs the correct answer.
Throughout, probabilities involving quantum algorithms will be also taken over their measurements.

Note that one can trivially compute $Mx$ (for $M\in \F_2^{n\times n}$) in time $O(n^2)$, so the interesting case is where one assumes $\ALG_M$ takes sub-quadratic time.
We would like to transform such a nontrivial average-case algorithm into a nontrivial \emph{worst-case} quantum algorithm $\ALG_M'$ that computes $Mx$ with high probability for \emph{every} vector $v \in \F_2^n$.
In other words, given $\delta>0$ and a sub-quadratic quantum algorithm $\ALG_M$ satisfying equation~\eqref{eq:avgcase}, we wish to design a worst-case quantum algorithm ${\ALG_M'}$ satisfying
    \begin{equation*}
    \forall x \in \F_2^n \quad
    \Pr[\ALG_M'(x) = Mx] \geq 1 - \delta\;,
    \end{equation*}
while keeping the complexity sub-quadratic.

\paragraph{Warmup: the 99\% regime.}
We start with the elementary case where the average-case guarantee is in the \emph{high-agreement regime}: we have an average-case algorithm $\ALG_M$ satisfying, say, $\Pr_{x}[\ALG_M(x)=Mx] \geq 0.99$.
In this case, a simple local correction procedure based on linearity testing~\cite{BLR90} can be used to obtain  a worst-case algorithm that succeeds with high probability on all inputs.

To see this, consider the worst-case algorithm $\ALG'$ that receives $x \in \F_2^{n}$ and first samples uniformly at random $r \in \F_2^{n}$.
Next, writing $x = (x-r) + r$, the algorithm $\ALG'$ computes
\begin{equation*}
    \label{eq:tech:self-corr}
    \ALG_M(x-r) + \ALG_M(r)\;.    
\end{equation*}
By union bound, we have $\Pr[\ALG'(x) = Mx] \geq 1 - 2 \cdot 0.01 > 0.9$ \emph{for all} vectors $x \in \F^{n}$.
The error probability can be further reduced by repeating the procedure and ruling by majority. Note that, in this regime, the argument holds equally for classical and for quantum algorithms.

Unfortunately, such an approach breaks down in the low-agreement regime, when the average-case guarantee is weaker (if the algorithm succeeds on only $1\%$ of the inputs, say).
Here, when trying to self-correct as above, the majority of random choices would lead to a wrong output, and so the self-correction approach seems hopeless.

Indeed, consider the counterexample where the average-case algorithm $\ALG_M(x)$ outputs $Mx$ in case the first coordinate of $x$ is $0$, and otherwise returns zero.
In this case we have $\Pr_{x}[\ALG_M(x)=Mx] \geq 1/2$ (since we are working over $\F_2^{n}$), yet no decomposition of~$x$ as described above could self-correct if the first coordinate of~$x$ is~$1$: any such composition would have a summand whose first coordinate~$1$, where $\ALG_M$ fails.
More generally, one can show that in the 1\% regime it is impossible to construct nontrivial worst-case to average-case reductions for uniform \emph{classical} algorithms for arbitrary linear problems~\cite{HS26}.

\subsection{An additive combinatorics approach for the 1\% regime}
While classical reductions are impossible, the quantum setting provides us with the power to efficiently verify purported solutions, which in turn powers up an additive combinatorics approach for constructing worst-case to average-case reductions for all linear problems \cite{asadi2022worst,AsadiGolovnevGurShinkarSubramanian2024QuantumWCAverageLinear}.

\paragraph{Quantum verification.}
We will need a quantum algorithm that receives a matrix $M\in\F_2^{n\times n}$, a vector $x\in\F_2^n$, and a purported answer $b\in\F_2^n$, and decides whether $Mx=b$ in sub-quadratic time.
With standard quantum oracle access to the above, we can emulate a quantum oracle $e$ that indicates errors in each coordinate of $b$ as follows:
\[
  e(i)=b_i+\sum_{j=1}^n M_{ij}x_j.
\]

Evaluating this oracle (possibly in superposition) takes $O(n)$ queries. Since $b=Mx$ exactly when $e(i)$ vanishes for all $i\in[n]$, we can use Grover's search to reduce verification to searching a non-zero entry of the error indicator $e$. This requires $O(\sqrt n)$ coordinate checks, giving a total of $O(n^{3/2})$ queries and $\widetilde O(n^{3/2})$ time for verification with high probability.

We remark that the details of the actual procedure are more involved, as one needs a one-sided error oracle and the verification oracle must be kept coherent so it can be later used as a sub-procedure. However, we ignore these issues in this survey and refer the reader to \cite{AsadiGolovnevGurShinkarSubramanian2024QuantumWCAverageLinear} for details.

\paragraph{Extending the set of correctly-computable inputs.} Given the above procedure for verifying linear problems, we can easily boost the correctness of each input that is accepted with nonnegligible probability by the average-case algorithm (by trying several times and verifying the answers).
However, in the $1\%$ regime given by equation~\eqref{eq:avgcase}, it could be the case that for most of the inputs the algorithm is \emph{incorrect} with probability $1$.
Hence, the goal is to extend the set of inputs that are accepted with substantial probability.

Consider the following naive approach. Denote the set of inputs upon which the average-case algorithm is correct (with nonnegligible probability) by $A$.
We can now compute any input in $b \in A+A$ by writing $b = a_1 + a_2$, where $a_1,a_2 \in A$, and returning $\ALG_M(a_1) + \ALG_M(a_2)$.
Using the quantum verification procedure, we can then amplify the success probability to a value arbitrarily close to~1.
Similarly, we can further extend the set of inputs our algorithm can compute by decomposing any element of $tA$ into $t$ summands, for some $t \geq 2$ of our choice.

However, the above approach suffers from the following two flaws. First, note that computing an element of $tA$ as above requires $\Omega(t)$ invocations of $\ALG_M$, which becomes expensive as $t$ gets larger.
Furthermore, there is no guarantee that $tA$ becomes larger with $t$; for example, if $A$ is a subspace then $tA=A$.
Nevertheless, we next show how methods from additive combinatorics can be used to overcome both of these hurdles together.

\paragraph{Local correction via Bogolyubov's lemma.}
Suppose $\Pr_{x}[\ALG_M(x)=M x] \geq \alpha$, and denote the  the set of ``good'' inputs (i.e., accepted with substantial probability) by
$$A = \{x \in \F_2^n \;:\; \Pr[\ALG_M(x) = Mx] \geq \alpha/2\},$$
where the probability is now only over the measurement outcomes.
By Markov's inequality, we have $|A|/2^n \geq \alpha/2$.
In the 1\% regime, where $\alpha>0$ is a constant, this means that there exists a dense set $A$ for which the algorithm $\ALG_M$ can compute each $a\in A$ correctly with constant probability.

Bogolyubov's lemma now solves the first difficulty mentioned above by telling us that it suffices to consider the 4-fold sumset of~$A$, as long as one is willing to restrict to a large subspace.
More precisely, it asserts that there exists a subspace $V\subseteq4A$ with
$\codim(V)\leq\alpha^{-2}$.
This suggests an approach for additive local-correction of elements in the Bogolyubov subspace $V$, as every $v\in V$ can be written as $v=a_1+a_2+a_3+a_4$ with $a_1,a_2,a_3,a_4\in A$.
Thus, by linearity, we can locally correct $v$ by invoking the average-case algorithm $\ALG_M$ on all $a_i$ and outputting $\ALG_M(a_1)+\ALG_M(a_2)+\ALG_M(a_3)+\ALG_M(a_4)$.
Since $\ALG_M$ is correct on each $a\in A$ with probability at least $\alpha/2$, and since we have a sub-quadratic quantum verification procedure, we can improve the success probability of this approach to any constant $1-\delta$ using $\poly(1/\alpha)$ repetitions and sub-quadratic time.

However, there remain two main gaps between the observation above and a genuine worst-case to average-case reduction.
First, note that Bogolyubov's lemma only asserts that a linear decomposition to four elements of $A$ exists; it does not tells us how to algorithmically find it.
Second, the approach above only tells us how to locally-correct elements of the Bogolyubov subspace $V$.
But how can one handle inputs that are neither in $V$ nor in $A$?

\paragraph{The Bogolyubov subspace.} To deal with the first gap, we need a \emph{supersaturation} statement for Bogolyubov's lemma: one that shows not only the existence of a linear decomposition, but also that such decompositions exist in abundance, and can thus be found via random sampling.
We will also need to \emph{learn} a concise description of the Bogolyubov subspace, in order to handle inputs that lie outside of it.

Fortunately, the standard Fourier-analytic proof of Bogolyubov's lemma provides substantial information about the promised subspace $V\subseteq 4A$:
it can be characterized as the space orthogonal to the span of all the large Fourier coefficients of the set $A$.
More precisely, denoting $\mathrm{Spec}_A(\gamma) = \{r \in \F^n \setminus \{0\} : |\widehat{1_A}(r)| \geq \gamma\}$, we can take $V = \mathrm{Spec}_A(\gamma)^{\perp}$ for an appropriate choice of $\gamma = \poly(\alpha)$ (for instance, $\gamma = \alpha^{3/2}/4$ works).
It then follows from the proof arguments that, for every $v\in V$,
\[
 \Pr_{a_1,a_2,a_3\in A}
 [v-a_1-a_2-a_3\in A] \geq \poly(\alpha)
\]
(see \cite[Lemma~6.1]{AsadiGolovnevGurShinkarSubramanian2024QuantumWCAverageLinear}).
Thus, we may sample $a_1,a_2,a_3$ from $A$ and set $a_4=v-a_1-a_2-a_3$, so that with probability at least $\poly(\alpha)$ we obtain the desired linear combination.
As before, the probability can be boosted by repeating the process several times and using our quantum verification procedure.
Finally, the quantum Goldreich-Levin algorithm~\cite{adcock2002quantum} can be used to efficiently learn the set $\mathrm{Spec}_A(\gamma)$, from which the Bogolyubov subspace~$V$ is specified.

We remark that this strategy requires coherent membership access to the good-input set and the ability to sample approximately uniformly from it, which can be done using an approximate threshold construction and robustness to membership errors (see \cite{AsadiGolovnevGurShinkarSubramanian2024QuantumWCAverageLinear}).

\paragraph{Sparse-shift tessellation.} Finally, it remains to deal with the case of inputs that are \emph{outside} of the Bogolyubov subspace $V$.
Recall that we started with a dense subset $A$ of inputs where we can solve the problem, and so far we have only extended the set of inputs we can handle to include another dense set $V$ -- which might be sparser than $A$ itself.
The key point, however, is that $V$ is a \emph{subspace}, and so we can use its linear structure to efficiently shift any element of $\F_2^n$ into it.

More precisely, we argue that given the description of $V$ that we obtained above, for every $x \in \F_2^n$ we can find a ``sparse shift'' $s \in \F_2^n$ of Hamming weight $|s|\leq\mathrm{codim}(V)$ such that $x+s \in V$.
To see this, first consider the special case where $V$ is a subcube $\{x \in \F_2^n \;:\; x_i = 0 \quad \forall i\in S\}$ for a set $S\subseteq [n]$ of size $\mathrm{codim}(V)$.
In this case, we obtain the claim by choosing the shift $s$ satisfying $s_i = x_i$ for $i \in S$ and $s_i = 0$ for $i\notin S$.
For a general subspace $V$, we can write down the system of $\mathrm{codim}(V)$ linear constraints that define $V$, express it in row echelon form, then choose $S$ to be the set of pivots.

Now, to locally-correct any $x \in \F_2^n$, we write $x = v+s$ for $v\in V$ and $s \in \F_2^n$ with $|s| = \poly(1/\alpha)$.
We then apply the local correction procedure for the Bogolyubov space to obtain $Mv$, and we  compute $Ms$ directly in time $|s|\cdot n = \poly(1/\alpha) \cdot n$ using $\poly(1/\alpha)$ queries to the matrix~$M$.
Hence, we obtain $Mx$ with high probability, which concludes the outline for our worst-case to average-case reduction.

\subsection{Beyond the linear barrier}
We conclude by discussing a recent extension of the additive combinatorics framework for quantum worst-case to average-case reductions beyond linear problems; namely, by considering the natural next step of \emph{quadratic problems}. The technical details are beyond the scope of this survey, and so below we only briefly provide a bird's eye view of approach. See \cite{CGGW26} for details.

Consider a (high-dimensional) quadratic polynomial map $Q:\F_2^n\to \F_2^n$, and a quantum algorithm $\ALG$ with the average-case guarantee $\Pr_{x}[\ALG(x)=Q(x)] \geq \alpha$, for some constant $\alpha>0$.
As before, denote by $A \subseteq \F_2^n$ the set of inputs on which $\ALG$ is correct with nonnegligible probability.
An obvious problem that arises when attempting to obtain a worst-case algorithm for computing $Q$ using the additive combinatorics framework above is that the additive constraints induced by sumsets do not respect quadratic structure; in other words, we cannot locally correct a quadratic evaluation $Q(v)$ via a linear decomposition $v = \sum_i a_i$, as $\sum_i Q(a_i)$ is not necessarily equal to $Q(v)$.

Instead, we would like to capitalize on the additive relations of quadratic polynomials induced by the Gowers $U^3$-norm. For instance, observe that for any quadratic polynomial $q:\F_2^n\to \F_2$ and $x,y,z \in \F_2^n$, it holds that
\begin{equation} \label{eq:cube}
    q(x+y+z) = q(0) + q(x) + q(y) + q(z) + q(x+y) + q(x+z) + q(y+z),
\end{equation}
which follows from the fact that the third discrete derivative of $q$ vanishes.
This motivates the need for the following Bogolyubov-type theorem, which respects the additive constraints implied by quadratic structure.

\begin{theorem}[Quadratic Bogolyubov] \label{thm:QBogo}
    If $A\subseteq \F_2^n$ has density $|A|/2^n \geq \alpha$, then $3A$ contains a quadratic variety $V=\{x:q_1(x)=c_1,\ldots,q_k(x)=c_k\}$ (for $c_i \in\F_2$ and $\deg q_i\leq2$) of codimension $\poly(1/\alpha)$ such that the following holds:
    for every $x\in V$, there exist $a_1, \dots, a_7 \in A$ such that $x=a_1+a_2+a_3+a_4+a_5+a_6+a_7$ and
    $$q(x) = q(a_1) +q(a_2) +q(a_3) +q(a_4) +q(a_5) +q(a_6) +q(a_7)$$
    for every quadratic polynomial $q: \F_2^n \to \F_2$.
\end{theorem}

Informally, the points $x, a_1, \dots, a_7$ lie in a combinatorial ``cube'' as in equation~\eqref{eq:cube}, which is why the stated quadratic identity holds.
We stress that, while the quadratic Bogolyubov theorem provides the strong guarantee that all seven points $a_1, \dots, a_7$ lie in the set $A$, this comes at the cost that the structured set $V$ is no longer a linear subspace, but rather a quadratic variety.
The proof of \Cref{thm:QBogo} relies on higher-order Fourier analytic techniques, in particular the regularity-type machinery developed by Green and Tao \cite{green2006montreal, green2012newboundsszemeredistheorem}.
(We note that a similar result was independently discovered by Peluse \cite{peluse2026}, motivated by purely combinatorial applications.)

With help from the previous theorem, we can try to implement the strategy outlined in the linear setting to our quadratic problem.
Indeed, obtaining an efficient (sub-cubic) quantum verification procedure for quadratic polynomials is fairly straightforward, analogously to how it was done before.
However, the structure of quadratic varieties imposes several additional difficulties for worst-case to average-case reductions via additive local correction.
The two main challenges are:
\begin{enumerate}
    \item An algorithmic ``quadratic tesselation lemma''.
    Whereas finding a sparse shift into a subspace can be done via elementary linear algebra techniques, this is no longer the case for quadratic varieties.
    In the quadratic setting, we need the following statement:
    given a quadratic variety $V$ via $k$ quadratic constraints $\{q_i(x) = 0\}_{i\in[k]}$, and given any $x \in \F_2^n$, we can efficiently find a sparse shift $s\in\F_2^n$ such that $x+s \in V$ and $|s|=O(k)$.
    \item An implicit quadratic Goldreich-Levin theorem.
    Whereas in the linear case we could learn a Bogolyubov subspace using $\Tilde{O}(1)$ quantum queries to a dense set $A$ via the quantum Goldreich-Levin theorem, learning quadratic varieties require $\Omega(n)$ quantum queries by information-theoretic reasons alone.
    In order to lower the query complexity of our algorithm (which is essential for this application), we must be able to efficiently \emph{query} a large quadratic Fourier coefficient of~$A$, rather than explicitly learning it.
\end{enumerate}
Both of these challenges lead to new algorithms of independent interest, contributing to the results unveiled by the connections between quantum information theory and additive combinatorics that were the topic of this survey.
We believe that much is left unexplored, and invite the reader to contribute to the interaction between these beautiful areas.

\bibliographystyle{amsalpha}
\bibliography{references_compact}

@book{TaoVu2006,
  author        = {Terence Tao and Van H. Vu},
  title         = {Additive combinatorics},
  series        = {Cambridge Studies in Advanced Mathematics},
  volume        = {105},
  publisher     = {Cambridge University Press},
  year          = {2006},
  doi           = {10.1017/CBO9780511755149},
}

@article{TaoZiegler:2010,
  author        = {Tao, Terence and Ziegler, Tamar},
  title         = {The inverse conjecture for the {Gowers} norm over finite fields via the correspondence principle},
  journal       = {Anal. PDE},
  volume        = {3},
  number        = {1},
  pages         = {1--20},
  year          = {2010},
  doi           = {10.2140/apde.2010.3.1},
}

@article{TaoZiegler:2012,
  author        = {Tao, Terence and Ziegler, Tamar},
  title         = {The inverse conjecture for the {Gowers} norm over finite fields in low characteristic},
  journal       = {Ann. Comb.},
  volume        = {16},
  number        = {1},
  pages         = {121--188},
  year          = {2012},
}

@article{BergelsonTaoZiegler2010,
  author        = {Bergelson, Vitaly and Tao, Terence and Ziegler, Tamar},
  title         = {An inverse theorem for the uniformity seminorms associated with the action of {$\mathbb{F}_p^\infty$}},
  journal       = {Geom. Funct. Anal.},
  volume        = {19},
  number        = {6},
  pages         = {1539--1596},
  year          = {2010},
  doi           = {10.1007/s00039-010-0051-1},
}

@misc{Bao:near-extremizers,
  author        = {Zongbo Bao and Jop Bri\"et and Davi {Castro-Silva} and Philippe van Dordrecht and Jonas Helsen},
  title         = {On {Clifford} hierarchy testing and near-extremizers of noncommutative uniformity norms},
  year          = {2026},
  howpublished  = {\href{https://arxiv.org/abs/2605.26983}{arXiv:2605.26983}},
}

@article{AlonRM,
  author        = {Alon, N. and Kaufman, T. and Krivelevich, M. and Litsyn, S. and Ron, D.},
  title         = {Testing {Reed}-{Muller} codes},
  journal       = {IEEE Trans. Inf. Theory},
  volume        = {51},
  number        = {11},
  pages         = {4032--4039},
  year          = {2005},
  doi           = {10.1109/TIT.2005.856958},
}

@misc{JamneshanUnal:2026,
  author        = {Asgar Jamneshan and Berke \"{U}nal},
  title         = {Quantum uniformity norms are pullbacks of matrix-valued uniformity norms},
  year          = {2026},
  howpublished  = {\href{https://arxiv.org/abs/2606.16862}{arXiv:2606.16862}},
}

@article{JamneshanThom:2026,
  author        = {Jamneshan, Asgar and Thom, Andreas},
  title         = {Quadratic maps between non-abelian groups},
  journal       = {Math. Proc. Cambridge Philos. Soc.},
  volume        = {181},
  number        = {1},
  pages         = {813--837},
  year          = {2026},
  doi           = {10.1017/S0305004126101911},
}

@article{ChiffreOzawaThom:2019,
  author        = {Chiffre, Marcus~De and Ozawa, Narutaka and Thom, Andreas},
  title         = {Operator algebraic approach to inverse and stability theorems for amenable groups},
  journal       = {Mathematika},
  volume        = {65},
  number        = {1},
  pages         = {98--118},
  year          = {2019},
  doi           = {10.1112/s0025579318000335},
}

@article{GowersHatami:2017,
  author        = {Gowers, W.~T. and Hatami, O.},
  title         = {Inverse and stability theorems for approximate representations of finite groups},
  journal       = {Mat. Sb.},
  volume        = {208},
  number        = {12},
  pages         = {70--106},
  year          = {2017},
  doi           = {10.4213/sm8872},
}

@misc{vidick:braiding,
  author        = {Vidick, Thomas},
  title         = {{Pauli} braiding},
  year          = {2017},
  howpublished = {\href{https://mycqstate.wordpress.com/2017/06/28/pauli-braiding/}{MyCQstate blog}},
  url           = {https://raw.githubusercontent.com/vidick/pdfs/master/pauli_braiding_1.pdf},
}

@article{eisner2012large,
  author        = {Eisner, Tanja and Tao, Terence},
  title         = {Large values of the {Gowers}-{Host}-{Kra} seminorms},
  journal       = {J. Anal. Math.},
  volume        = {117},
  pages         = {133--186},
  year          = {2012},
  doi           = {10.1007/s11854-011-0033-6},
}

@article{Sanders12,
  author        = {Sanders, Tom},
  title         = {On the {Bogolyubov}{\textendash}{Ruzsa} lemma},
  journal       = {Anal. PDE},
  volume        = {5},
  number        = {3},
  pages         = {627--655},
  year          = {2012},
}

@inproceedings{ArunachalamCastroSilvaDuttGur2025AlgPFR,
  author        = {Arunachalam, Srinivasan and Castro{-}Silva, Davi and Dutt, Arkopal and Gur, Tom},
  title         = {Classical and quantum polynomial {Freiman}-{Ruzsa} algorithms},
  booktitle     = {Proc. {ITCS}},
  pages         = {11:1--11:8},
  year          = {2026},
  doi           = {10.4230/LIPIcs.ITCS.2026.11},
}

@inproceedings{AsadiGolovnevGurShinkarSubramanian2024QuantumWCAverageLinear,
  author        = {Vahid R. Asadi and Alexander Golovnev and Tom Gur and Igor Shinkar and Sathyawageeswar Subramanian},
  title         = {Quantum worst-case to average-case reductions for all linear problems},
  booktitle     = {Proc. {ACM--SIAM SODA}},
  pages         = {2535--2567},
  year          = {2024},
  doi           = {10.1137/1.9781611977912.9},
}

@misc{green2012newboundsszemeredistheorem,
  author        = {Ben Green and Terence Tao},
  title         = {New bounds for {Szemer\'edi}'s theorem, {Ia}: progressions of length 4 in finite field geometries revisited},
  year          = {2012},
  howpublished  = {\href{https://arxiv.org/abs/1205.1330}{arXiv:1205.1330}},
}

@misc{peluse2026,
  author        = {Sarah Peluse},
  title         = {Another proof of the {$U^4(\mathbf{F}_p^n)$}-inverse theorem},
  year          = {2026},
  howpublished  = {\href{https://arxiv.org/abs/2609.15788}{arXiv:2609.15788}},
}

@mastersthesis{damanikMScThesisAfstudeerscriptie,
  author        = {Damanik, Raja},
  title         = {Optimality in stabilizer testing},
  school        = {University of Amsterdam},
  year          = {2018},
  url           = {https://eprints.illc.uva.nl/id/eprint/1622/1/MoL-2018-09.text.pdf},
}

@inproceedings{ChenGongYeZhang25,
  author        = {Chen, Sitan and Gong, Weiyuan and Ye, Qi and Zhang, Zhihan},
  title         = {Stabilizer bootstrapping: {A} recipe for efficient agnostic tomography and magic estimation},
  booktitle     = {Proc. {ACM STOC}},
  pages         = {429--438},
  year          = {2025},
  doi           = {10.1145/3717823.3718191},
}

@article{Gowers98,
  author        = {Gowers, W. T.},
  title         = {A new proof of {Szemer\'edi}'s theorem for arithmetic progressions of length four},
  journal       = {Geom. Funct. Anal.},
  volume        = {8},
  number        = {3},
  pages         = {529--551},
  year          = {1998},
  doi           = {10.1007/s000390050065},
}

@misc{CBADG26,
  author        = {Castro-Silva, Davi and Bri{\"e}t, Jop and Arunachalam, Srinivasan and Dutt, Arkopal and Gur, Tom},
  title         = {An algorithmic polynomial {Freiman}-{Ruzsa} theorem},
  year          = {2026},
  howpublished  = {\href{https://arxiv.org/abs/2604.04547}{arXiv:2604.04547}},
}

@inproceedings{BenSassonRonZewiTulsianiWolf14,
  author        = {Ben{-}Sasson, Eli and Ron{-}Zewi, Noga and Tulsiani, Madhur and Wolf, Julia},
  title         = {Sampling-based proofs of almost-periodicity results and algorithmic applications},
  booktitle     = {Proc. {ICALP}},
  pages         = {955--966},
  year          = {2014},
  doi           = {10.1007/978-3-662-43948-7_79},
}

@article{GowersGreenMannersTao25,
  author        = {Gowers, W. T. and Green, Ben and Manners, Freddie and Tao, Terence},
  title         = {On a conjecture of {Marton}},
  journal       = {Ann. Math.},
  volume        = {201},
  number        = {2},
  pages         = {515--549},
  year          = {2025},
  doi           = {10.4007/annals.2025.201.2.5},
}

@incollection{Green05,
  author        = {Green, Ben},
  title         = {Finite field models in additive combinatorics},
  booktitle     = {Surveys in Combinatorics 2005},
  series        = {London Mathematical Society Lecture Note Series},
  volume        = {327},
  pages         = {1--28},
  publisher     = {Cambridge University Press},
  year          = {2005},
  doi           = {10.1017/CBO9780511734885.002},
}

@article{Lovett12,
  author        = {Lovett, Shachar},
  title         = {Equivalence of polynomial conjectures in additive combinatorics},
  journal       = {Combinatorica},
  volume        = {32},
  number        = {5},
  pages         = {607--618},
  year          = {2012},
  doi           = {10.1007/s00493-012-2714-z},
}

@incollection{Ruzsa99,
  author        = {Ruzsa, Imre Z.},
  title         = {An analog of {Freiman}'s theorem in groups},
  booktitle     = {Structure Theory of Set Addition},
  series        = {Ast{\'e}risque},
  number        = {258},
  pages         = {323--326},
  publisher     = {Soci{\'e}t{\'e} Math{\'e}matique de France},
  year          = {1999},
  doi           = {10.24033/ast.457},
}

@article{GreenTao10,
  author        = {Green, Ben and Tao, Terence},
  title         = {An equivalence between inverse sumset theorems and inverse conjectures for the {$U^3$} norm},
  journal       = {Math. Proc. Cambridge Philos. Soc.},
  volume        = {149},
  number        = {1},
  pages         = {1--19},
  year          = {2010},
  doi           = {10.1017/S0305004110000186},
}

@misc{grewalEfficientLearningQuantum2024,
  author        = {Grewal, Sabee and Iyer, Vishnu and Kretschmer, William and Liang, Daniel},
  title         = {Efficient learning of quantum states prepared with few non-{Clifford} gates},
  year          = {2024},
  howpublished  = {\href{https://arxiv.org/abs/2305.13409}{arXiv:2305.13409}},
}

@article{lowLearningTestingAlgorithms2009,
  author        = {Low, Richard A.},
  title         = {Learning and testing algorithms for the {Clifford} group},
  journal       = {Phys. Rev. A},
  volume        = {80},
  number        = {5},
  pages         = {052314},
  year          = {2009},
  doi           = {10.1103/PhysRevA.80.052314},
}

@article{wangPropertyTestingUnitary2011,
  author        = {Wang, Guoming},
  title         = {Property testing of unitary operators},
  journal       = {Phys. Rev. A},
  volume        = {84},
  number        = {5},
  pages         = {052328},
  year          = {2011},
  doi           = {10.1103/PhysRevA.84.052328},
}

@article{buQuantumHighOrderAnalysis2025,
  author        = {Bu, Kaifeng and Gu, Weichen and Jaffe, Arthur},
  title         = {Quantum higher-order {Fourier} analysis and the {Clifford} hierarchy},
  journal       = {Proc. Natl. Acad. Sci. USA},
  volume        = {122},
  number        = {45},
  pages         = {e2515667122},
  year          = {2025},
  doi           = {10.1073/pnas.2515667122},
}

@article{bravyiSimulationQuantumCircuits2019,
  author        = {Bravyi, Sergey and Browne, Dan and Calpin, Padraic and Campbell, Earl and Gosset, David and Howard, Mark},
  title         = {Simulation of quantum circuits by low-rank stabilizer decompositions},
  journal       = {{Quantum}},
  volume        = {3},
  pages         = {181},
  year          = {2019},
  doi           = {10.22331/q-2019-09-02-181},
}

@inproceedings{BLR90,
  author        = {Blum, Manuel and Luby, Michael and Rubinfeld, Ronitt},
  title         = {Self-testing/correcting with applications to numerical problems},
  booktitle     = {Proc. {ACM STOC}},
  pages         = {73--83},
  year          = {1990},
}

@misc{hinsche2025cliffordtestingalgorithmslower,
  author        = {Marcel Hinsche and Zongbo Bao and Philippe van Dordrecht and Jens Eisert and Jop Bri\"et and Jonas Helsen},
  title         = {{Clifford} testing: algorithms and lower bounds},
  year          = {2025},
  howpublished  = {\href{https://arxiv.org/abs/2510.07164}{arXiv:2510.07164}},
}

@article{lovett2015exposition,
  author        = {Lovett, Shachar},
  title         = {An exposition of {Sanders}' quasi-polynomial {Freiman}-{Ruzsa} theorem},
  journal       = {Theory of Computing},
  pages         = {1--14},
  year          = {2015},
}

@misc{green2006montreal,
  author        = {Green, Ben},
  title         = {{Montreal} lecture notes on quadratic {Fourier} analysis},
  year          = {2006},
  howpublished  = {\href{https://arxiv.org/abs/math/0604089}{arXiv:math/0604089}},
}

@article{gowers2010true,
  author        = {Gowers, William T and Wolf, Julia},
  title         = {The true complexity of a system of linear equations},
  journal       = {Proc. Lond. Math. Soc.},
  volume        = {100},
  number        = {1},
  pages         = {155--176},
  year          = {2010},
}

@article{tulsiani2014quadratic,
  author        = {Tulsiani, Madhur and Wolf, Julia},
  title         = {Quadratic {Goldreich}{\textendash}{Levin} theorems},
  journal       = {SIAM J. Comput.},
  volume        = {43},
  number        = {2},
  pages         = {730--766},
  year          = {2014},
  doi           = {10.1137/12086827X},
}

@inproceedings{goldreich1989decomp,
  author        = {Goldreich, O. and Levin, L. A.},
  title         = {A hard-core predicate for all one-way functions},
  booktitle     = {Proc. {ACM STOC}},
  pages         = {25--32},
  year          = {1989},
  doi           = {10.1145/73007.73010},
}

@inproceedings{trevisan2009regularity,
  author        = {Trevisan, Luca and Tulsiani, Madhur and Vadhan, Salil},
  title         = {Regularity, boosting, and efficiently simulating every high-entropy distribution},
  booktitle     = {Proc. {IEEE CCC}},
  pages         = {126--136},
  year          = {2009},
}

@inproceedings{kim2023cubic,
  author        = {Kim, Dain and Li, Anqi and Tidor, Jonathan},
  title         = {Cubic {Goldreich}-{Levin}},
  booktitle     = {Proc. {ACM--SIAM SODA}},
  pages         = {4846--4892},
  year          = {2023},
}

@inproceedings{mehraban2024quadratic,
  author        = {Mehraban, Saeed and Tahmasbi, Mehrdad},
  title         = {Quadratic lower bounds on the approximate stabilizer rank: a probabilistic approach},
  booktitle     = {Proc. {ACM STOC}},
  pages         = {608--619},
  year          = {2024},
  doi           = {10.1145/3618260.3649733},
}

@inproceedings{tao2007structure,
  author        = {Tao, Terence},
  title         = {Structure and randomness in combinatorics},
  booktitle     = {Proc. {IEEE FOCS}},
  pages         = {3--15},
  year          = {2007},
}

@inproceedings{oliveira2017pseudodeterministic,
  author        = {Oliveira, Igor C and Santhanam, Rahul},
  title         = {Pseudodeterministic constructions in subexponential time},
  booktitle     = {Proc. {ACM STOC}},
  pages         = {665--677},
  year          = {2017},
}

@inproceedings{santhanam2007circuit,
  author        = {Santhanam, Rahul},
  title         = {Circuit lower bounds for {Merlin}-{Arthur} classes},
  booktitle     = {Proc. {ACM STOC}},
  pages         = {275--283},
  year          = {2007},
}

@article{chen2022beyond,
  author        = {Chen, Lijie and Hirahara, Shuichi and Oliveira, Igor Carboni and Pich, J{\'a}n and Rajgopal, Ninad and Santhanam, Rahul},
  title         = {Beyond natural proofs: hardness magnification and locality},
  journal       = {J. ACM},
  volume        = {69},
  number        = {4},
  pages         = {1--49},
  year          = {2022},
}

@inproceedings{cohen2021structure,
  author        = {Cohen, Alex and Moshkovitz, Guy},
  title         = {Structure vs. randomness for bilinear maps},
  booktitle     = {Proc. {ACM STOC}},
  pages         = {800--808},
  year          = {2021},
}

@inproceedings{bhattacharyya2010optimal,
  author        = {Bhattacharyya, Arnab and Kopparty, Swastik and Schoenebeck, Grant and Sudan, Madhu and Zuckerman, David},
  title         = {Optimal testing of {Reed}-{Muller} codes},
  booktitle     = {Proc. {IEEE FOCS}},
  pages         = {488--497},
  year          = {2010},
}

@inproceedings{BrietCastroSilva2025QuadraticGoldreichLevin,
  author        = {Bri{\"e}t, Jop and Castro{-}Silva, Davi},
  title         = {A near-optimal quadratic {Goldreich}-{Levin} algorithm},
  booktitle     = {Proc. {ACM--SIAM SODA}},
  pages         = {6233--6239},
  year          = {2026},
  doi           = {10.1137/1.9781611978971.224},
}

@inproceedings{alweiss2020improved,
  author        = {Alweiss, Ryan and Lovett, Shachar and Wu, Kewen and Zhang, Jiapeng},
  title         = {Improved bounds for the sunflower lemma},
  booktitle     = {Proc. {ACM STOC}},
  pages         = {624--630},
  year          = {2020},
}

@inproceedings{tao2007dichotomy,
  author        = {Tao, Terence},
  title         = {The dichotomy between structure and randomness, arithmetic progressions, and the primes},
  booktitle     = {Proc. {ICM} (Madrid, 2006)},
  pages         = {581--608},
  year          = {2007},
}

@article{GreenTao08,
  author        = {Ben Green and Terence Tao},
  title         = {An inverse theorem for the {Gowers} {$U^3(G)$} norm},
  journal       = {Proc. Edinb. Math. Soc.},
  volume        = {51},
  number        = {1},
  pages         = {73--153},
  year          = {2008},
  doi           = {10.1017/S0013091505000325},
}

@inproceedings{Samorodnitsky07,
  author        = {Samorodnitsky, Alex},
  title         = {Low-degree tests at large distances},
  booktitle     = {Proc. {ACM STOC}},
  pages         = {506--515},
  year          = {2007},
  doi           = {10.1145/1250790.1250864},
}

@book{HatamiHatamiLovett2019HOFA,
  author        = {Hamed Hatami and Pooya Hatami and Shachar Lovett},
  title         = {Higher-order {Fourier} analysis and applications},
  series        = {Foundations and Trends in Theoretical Computer Science},
  volume        = {13},
  pages         = {247--448},
  publisher     = {Now Publishers},
  year          = {2019},
  doi           = {10.1561/0400000064},
}

@inproceedings{alon2003testing,
  author        = {Alon, Noga and Kaufman, Tali and Krivelevich, Michael and Litsyn, Simon and Ron, Dana},
  title         = {Testing low-degree polynomials over {GF}(2)},
  booktitle     = {Proc. {RANDOM}},
  pages         = {188--199},
  year          = {2003},
}

@misc{montanaro2017learning,
  author        = {Montanaro, Ashley},
  title         = {Learning stabilizer states by {Bell} sampling},
  year          = {2017},
  howpublished  = {\href{https://arxiv.org/abs/1707.04012}{arXiv:1707.04012}},
}

@article{gross2021schur,
  author        = {Gross, David and Nezami, Sepehr and Walter, Michael},
  title         = {{Schur}{\textendash}{Weyl} duality for the {Clifford} group with applications: property testing, a robust {Hudson} theorem, and de {Finetti} representations},
  journal       = {Commun. Math. Phys.},
  volume        = {385},
  number        = {3},
  pages         = {1325--1393},
  year          = {2021},
  doi           = {10.1007/s00220-021-04118-7},
}

@inproceedings{grewalImprovedStabilizerEstimation2024,
  author        = {Grewal, Sabee and Iyer, Vishnu and Kretschmer, William and Liang, Daniel},
  title         = {Improved stabilizer estimation via {Bell} difference sampling},
  booktitle     = {Proc. {ACM STOC}},
  pages         = {1352--1363},
  year          = {2024},
  doi           = {10.1145/3618260.3649738},
  ids           = {grewalImprovedStabilizerEstimation2024a},
}

@inproceedings{ad2025testing,
  author        = {Arunachalam, Srinivasan and Dutt, Arkopal},
  title         = {Polynomial-time tolerant testing stabilizer states},
  booktitle     = {Proc. {ACM STOC}},
  pages         = {1234--1241},
  year          = {2025},
  doi           = {10.1145/3717823.3718277},
}

@inproceedings{bvdh2025testing,
  author        = {Bao, Zongbo and van Dordrecht, Philippe and Helsen, Jonas},
  title         = {Tolerant testing of stabilizer states with a polynomial gap via a generalized uncertainty relation},
  booktitle     = {Proc. {ACM STOC}},
  pages         = {1254--1262},
  year          = {2025},
  doi           = {10.1145/3717823.3718201},
}

@inproceedings{mt2025testing,
  author        = {Mehraban, Saeed and Tahmasbi, Mehrdad},
  title         = {Improved bounds for testing low stabilizer complexity states},
  booktitle     = {Proc. {ACM STOC}},
  pages         = {1222--1233},
  year          = {2025},
  doi           = {10.1145/3717823.3718228},
}

@misc{abd2024note,
  author        = {Arunachalam, Srinivasan and Bravyi, Sergey and Dutt, Arkopal},
  title         = {A note on polynomial-time tolerant testing stabilizer states},
  year          = {2024},
  howpublished  = {\href{https://arxiv.org/abs/2410.22220}{arXiv:2410.22220}},
}

@inproceedings{ad2026structure,
  author        = {Arunachalam, Srinivasan and Dutt, Arkopal},
  title         = {Learning stabilizer structure of quantum states},
  booktitle     = {Proc. {ACM STOC}},
  pages         = {1949--1959},
  year          = {2026},
  doi           = {10.1145/3798129.3800900},
}

@misc{ad2026tomoextent,
  author        = {Arunachalam, Srinivasan and Dutt, Arkopal},
  title         = {Tomography of quantum states with bounded extent},
  year          = {2026},
  howpublished  = {\href{https://arxiv.org/abs/2606.07425}{arXiv:2606.07425}},
  note          = {To appear in SODA'27},
}

@misc{adgg2026marton,
  author        = {Arunachalam, Srinivasan and Dutt, Arkopal and Grewal, Sabee and Gupte, Aparna},
  title         = {{Marton}'s conjecture in polynomial time},
  year          = {2026},
  howpublished  = {\href{https://arxiv.org/abs/2609.20771}{arXiv:2609.20771}},
}

@article{lovasz2007szemeredi,
  author        = {Lov{\'a}sz, L{\'a}szl{\'o} and Szegedy, Bal{\'a}zs},
  title         = {{Szemer\'edi}{\textquoteright}s lemma for the analyst},
  journal       = {Geom. Funct. Anal.},
  volume        = {17},
  number        = {1},
  pages         = {252--270},
  year          = {2007},
}

@article{lovitz2022new,
  author        = {Lovitz, Benjamin and Steffan, Vincent},
  title         = {New techniques for bounding stabilizer rank},
  journal       = {Quantum},
  volume        = {6},
  pages         = {692},
  year          = {2022},
}

@inproceedings{king2025triply,
  author        = {King, Robbie and Gosset, David and Kothari, Robin and Babbush, Ryan},
  title         = {Triply efficient shadow tomography},
  booktitle     = {Proc. {ACM--SIAM SODA}},
  pages         = {914--946},
  year          = {2025},
}

@article{feldman2009agnostic,
  author        = {Feldman, Vitaly and Gopalan, Parikshit and Khot, Subhash and Ponnuswami, Ashok Kumar},
  title         = {On agnostic learning of parities, monomials, and halfspaces},
  journal       = {SIAM J. Comput.},
  volume        = {39},
  number        = {2},
  pages         = {606--645},
  year          = {2009},
}

@inproceedings{HS26,
  author        = {Shuichi Hirahara and Nobutaka Shimizu},
  title         = {Optimal random self-reductions for all linear problems},
  booktitle     = {Proc. {ACM STOC}},
  year          = {2026},
}

@inproceedings{asadi2022worst,
  author        = {Asadi, Vahid R and Golovnev, Alexander and Gur, Tom and Shinkar, Igor},
  title         = {Worst-case to average-case reductions via additive combinatorics},
  booktitle     = {Proc. {ACM STOC}},
  pages         = {1566--1574},
  year          = {2022},
}

@misc{CGGW26,
  author        = {Castro-Silva, Davi and Golovnev, Alexander and Gur, Tom and Wolf, Julia},
  title         = {A Quadratic {Bogolyubov} Theorem and Quantum Worst-Case to Average-Case Reductions},
  year          = {2026},
  howpublished  = {\href{https://arxiv.org/abs/2612.09000}{arXiv:2612.09000}},
  eprint        = {2612.09000},
  archivePrefix = {arXiv},
  primaryClass  = {math.CO},
  url           = {https://arxiv.org/abs/2612.09000}
}

@inproceedings{adcock2002quantum,
  author        = {Adcock, Mark and Cleve, Richard},
  title         = {A quantum {Goldreich}-{Levin} theorem with cryptographic applications},
  booktitle     = {Proc. {STACS}},
  pages         = {323--334},
  year          = {2002},
}

@article{lovett2017additive,
  author        = {Lovett, Shachar},
  title         = {Additive combinatorics and its applications in theoretical computer science},
  journal       = {Theory of Computing},
  pages         = {1--55},
  year          = {2017},
}

@article{gottesman1999teleportation,
  author        = {Gottesman, Daniel and Chuang, Isaac L},
  title         = {Demonstrating the viability of universal quantum computation using teleportation and single-qubit operations},
  journal       = {Nature},
  volume        = {402},
  number        = {6760},
  pages         = {390--393},
  year          = {1999},
}

\end{document}